\documentclass[final,3p,times,number]{elsarticle}

\usepackage{amsmath,amssymb,amsthm,mathtools}
\usepackage{booktabs,graphicx}
\usepackage{algorithm,algpseudocode}
\usepackage{microtype}
\usepackage[hidelinks,bookmarksnumbered]{hyperref}
\IfFileExists{t1txtt.fd}{}{}
\allowdisplaybreaks[1]
\algrenewcommand{\algorithmicrequire}{\textbf{Input:}}
\algrenewcommand{\algorithmicensure}{\textbf{Output:}}
\newtheorem{theorem}{Theorem}
\newtheorem{lemma}[theorem]{Lemma}

\theoremstyle{definition}
\newtheorem{definition}[theorem]{Definition}
\theoremstyle{remark}

\newcommand{\R}{\mathbb{R}}

\newcommand{\dqlQ}{\mathcal{Q}}
\newcommand{\dqlI}{\mathbf{1}}
\newcommand{\dqlD}{\mathcal{D}}
\newcommand{\dqlB}{\mathcal{B}}
\newcommand{\dqlpr}{\partial}
\newcommand{\dqld}{\operatorname{dist}}
\newcommand{\dqltO}{\widetilde O}

\begin{document}
\vspace*{6pt}
\begin{frontmatter}

\title{Faster Greedy Algorithms and a Query Lower Bound for\texorpdfstring{\\}{ }Knapsack-Constrained Monotone Submodular Maximization}

\author[inst1]{Zheyu Jiang\fnref{equal}}
\ead{jiangzheyu24@mails.ucas.ac.cn}

\author[inst1]{Siyuan Chen\fnref{equal}}
\ead{chensiyuan221@mails.ucas.ac.cn}

\author[inst4]{Hongxiang Zhang}
\ead{hx123zhang@163.com}

\author[inst1]{Wenguo Yang}
\ead{yangwg@ucas.ac.cn}

\author[inst2,inst3]{Shengminjie Chen\corref{cor1}}
\ead{csmj@ict.ac.cn}
\cortext[cor1]{Corresponding author.}

\fntext[equal]{These authors share first authorship.}

\affiliation[inst1]{
    organization={School of Mathematical Sciences,
    University of Chinese Academy of Sciences},
    city={Beijing},
    postcode={100049},
    country={China}
}

\affiliation[inst2]{
    organization={State Key Lab of Processors,
    Institute of Computing Technology,
    Chinese Academy of Sciences},
    city={Beijing},
    postcode={100190},
    country={China}
}

\affiliation[inst3]{
    organization={School of Computer Science and Technology,
    University of Chinese Academy of Sciences},
    city={Beijing},
    postcode={100049},
    country={China}
}

\affiliation[inst4]{
    organization={School of Mathematics, China University of Mining and Technology},
    addressline={No.~1 University Road},
    city={Xuzhou},
    statesep={},
    state={Jiangsu},
    postcode={221116},
    cyp={\vskip-\baselineskip},
    country={China}
}

\begin{abstract}
We study how many value queries are needed to achieve the optimal
approximation ratio of $1-1/e$ for maximizing a nonnegative monotone
submodular function under a single knapsack constraint.
For a ground set of $n$ elements, previous greedy algorithms attain
this ratio using $O(n^4)$ queries. We give two deterministic algorithms.
The first uses $O(n^3)$ queries by matching the precision of each greedy
extension to the scale of the enumerated set. The second avoids pair
enumeration and uses $O(n^2)$ queries.
Conversely, every deterministic algorithm that guarantees $1-1/e$
requires $\Omega(n^{4/3})$ queries in the worst case, even with unit
costs and budget $\lfloor n^{2/3}\rfloor$.
We prove the lower bound by constructing oracle answers that admit a
monotone submodular extension with a hidden optimal set.
\end{abstract}

\appto\elsaddress{\vskip 72.5pt}
\end{frontmatter}
\vspace{-106.5pt}

\clearpage
\begingroup
\makeatletter
\renewcommand*\contentsname{\Large Contents}
\renewcommand*\l@section[2]{%
  \addpenalty{-\@highpenalty}\vskip 7.5pt
  \@dottedtocline{1}{0em}{1.9em}{\bfseries #1}{\bfseries #2}}
\renewcommand*\l@subsection{\@dottedtocline{2}{1.9em}{2.5em}}
\let\tmptocnumberline\numberline
\makeatother
\fontsize{10.5pt}{14pt}\selectfont
\tableofcontents
\endgroup
\clearpage

\section{Introduction}\label{sec:introduction}
Let $V$ be a ground set of $n$ elements.
Submodularity captures diminishing returns and underlies many problems
in combinatorial optimization. Following Edmonds's work on submodular
polyhedra~\cite{Edmonds1970}, the approximation algorithms of Nemhauser,
Wolsey, and Fisher~\cite{Nemhauser1978} laid the foundations for the
study of submodular maximization.
A set function $f:2^V\to\R$ is \emph{submodular} if
$f(X)+f(Y)\ge f(X\cup Y)+f(X\cap Y)$ for all $X,Y\subseteq V$, and
\emph{monotone} if $f(X)\le f(Y)$ whenever $X\subseteq Y$.
Examples of submodular functions include cut functions, matroid rank functions, and entropy.
In this work, we study monotone submodular maximization subject to a
single knapsack constraint
\begin{equation}\label{eq:intro-problem}
  \max\{f(S) : S\subseteq V,\ c(S)\le B\},
\end{equation}
where $f:2^V\to\R_{\ge 0}$ is nonnegative, monotone, and submodular,
$B>0$ is the budget, and $c:2^V\to\R_{\ge 0}$ is the modular cost
function given by $c(S)=\sum_{i\in S}c_i$ for item costs $c_i\ge0$.
This problem, known as \emph{budgeted submodular maximization},
arises in a wide range of applications, including influence maximization~\cite{Kempe2003,Nguyen2013},
document summarization~\cite{Lin2010},
feature selection~\cite{Zhang2026},
privacy-preserving selection~\cite{Zadicario2026},
and the selection of in-context examples under a token
budget~\cite{Kumari2024}.

Even with unit costs, problem~\eqref{eq:intro-problem} includes
maximum coverage. For every fixed $\varepsilon>0$, a polynomial-time
$(1-1/e+\varepsilon)$-approximation would imply
$\mathrm{P}=\mathrm{NP}$~\cite{Feige1998}.
Under a cardinality constraint, the greedy algorithm of
Nemhauser et al.~\cite{Nemhauser1978} attains $1-1/e$ by repeatedly
choosing an element of maximum marginal gain.
Nemhauser and Wolsey~\cite{NW1978} studied the best approximation
possible with a limited number of value queries.
Vondr\'ak's symmetry gap framework~\cite{Vondrak2013} shows that
any fixed improvement over $1-1/e$ requires exponentially many queries
in the worst case. These results leave open the query complexity of
attaining $1-1/e$ itself.

For general costs, Sviridenko~\cite{Sviridenko2004} attained
$1-1/e$ by enumerating triples before greedy extension, using
$O(n^5)$ value queries. Kulik et al.~\cite{Kulik2021} and
Feldman et al.~\cite{Feldman2023} showed that enumerating pairs
suffices, reducing the query complexity to $O(n^4)$.
Feldman et al.~\cite{Feldman2023} also combined singleton enumeration
with Greedy$^+$~\cite{Yaroslavtsev2020} to obtain a
$0.6174$-approximation in $O(n^3)$ queries.
This raises a quantitative question.

\begin{quote}
\emph{How many value queries does a deterministic algorithm need
to guarantee a $(1-1/e)$-approximation under a single knapsack constraint?}
\end{quote}

\subsection{Our results}
Let $Q_{\rm det}(n)$ denote the minimum worst-case number of value
queries among deterministic algorithms that always return a feasible
set of value at least $(1-1/e)$ times the optimum for
problem~\eqref{eq:intro-problem}. We count queries to arbitrary
subsets of $V$, including infeasible subsets.

\begin{theorem}\label{thm:main}
There are absolute constants $a_0,a_1>0$ such that, for all
sufficiently large $n$,
\[
   a_0 n^{4/3}\le Q_{\rm det}(n)\le a_1 n^2 .
\]
The upper bound is attained by a greedy algorithm. The lower bound
holds even for normalized functions with unit costs and budget
$\lfloor n^{2/3}\rfloor$.
\end{theorem}

The upper bound follows from Theorem~\ref{thm:quadratic} and the
lower bound from Theorem~\ref{thm:dql-lower}.
We first give a simpler $O(n^3)$-query algorithm
(Theorem~\ref{thm:greedy}) to explain how a coarser comparison of
marginal densities can preserve the exact approximation guarantee.

\subsection{Technical overview}
\paragraph{Reducing the cost of greedy extensions}
Previous algorithms for budgeted submodular
maximization~\cite{Sviridenko2004,Kulik2021,Feldman2023}
often combine partial enumeration with density greedy.
Specifically, density greedy starts from each enumerated
set $Y$ and repeatedly adds a feasible element of maximum
marginal gain per unit cost.
Enumerating all feasible pairs yields a $(1-1/e)$-approximation
using $O(n^4)$ value queries~\cite{Kulik2021,Feldman2023}.
Restricting the enumeration to singletons reduces the
query complexity to $O(n^3)$.
However, as shown by Kulik et al.~\cite{Kulik2021},
even for modular functions, the value of the resulting
solution can be arbitrarily close to half the optimal value.

To overcome this limitation, we refine both the enumeration
rule and the greedy extension.
For the enumeration, we associate each element $i$ with
a scale $s_i$ based on its singleton value and an interval
$I_i$ whose length depends on $s_i$.
We enumerate all feasible singletons and those feasible
pairs $\{i,j\}$ satisfying $I_i\cap I_j\neq\emptyset$.
To see the role of these intervals, fix an optimal solution
$O$ and let $Y$ be a maximum-value enumerated subset of $O$.
Order the elements of $O$ with those in $Y$ first.
When all feasible pairs are enumerated, the analysis of
Feldman et al.~\cite{Feldman2023} implies that each element
in $O\setminus Y$ contributes at most $f(Y)/2$ in this order.
Under our enumeration rule, however, some elements may
have larger marginal contributions.
We show that the intervals of such elements are pairwise
disjoint, which allows us to bound their total marginal
contribution. For the greedy extension, we apply truncated density
greedy to each enumerated set $Y$ with a scale $\delta$
proportional to $\max_{i\in Y}s_i$.
We implement this rule using integer buckets and lazy
evaluation~\cite{Minoux1978}.
Larger scales allow more pairs to be enumerated but
require fewer buckets per branch.
By charging each branch to an element of maximum scale
in $Y$, we bound the total number of value queries
per element by $O(n^2)$, yielding an overall query
complexity of $O(n^3)$.

\paragraph{Avoiding pair enumeration}
The above rule may still enumerate $O(n^2)$ pairs.
In Section~\ref{sec:quadratic}, we avoid pair enumeration
and reduce the query complexity to $O(n^2)$ while retaining
the $(1-1/e)$-approximation.
Our analysis distinguishes two cases.
If $\max_{i\in O}f(\{i\})\ge10^{-5}f(O)$, we show that
a constant number of greedy extensions per enumerated
singleton suffices.
We use truncated density greedy with single-element
augmentation and a modified density rule that replaces
the relative cost $c_i/(B-c(Y))$ by
$1-e^{-c_i/(B-c(Y))}$.
Each extension uses $O(n)$ value queries.
If all singleton values in $O$ are smaller, we show
that either \emph{Greedy+Singleton} already achieves
the desired approximation ratio or every element of
$O$ costs at most $10^{-4}B$.
In the latter case, we apply modified density greedy
from $\emptyset$ at geometrically decreasing cost scales,
temporarily increasing the marginal gains of elements
whose costs are at least the current scale.
Before repeating an extension at the same scale, we
discard enough of the selected elements to charge each
of them $O(n)$ value queries.
Each element is discarded at most once, and the final
extensions at all scales together use $O(n^2)$ queries.

\paragraph{Why a superlinear number of queries is necessary}
For the lower bound we give all elements unit cost and set
$k=\lfloor n^{2/3}\rfloor$. A natural reference value for a set $S$
is $1-\exp(-|S|/k)$. At size $k$ this is exactly the target ratio
when the optimum is one. We perturb these values so that every
feasible set recorded by the oracle falls strictly below the target.
The difficulty is to keep all the answers consistent with a single
monotone submodular function that has a much better set of size $k$.

We group queries into batches of linear size. Each batch determines
an interpolation function, and a cutoff prevents later batches from
changing any earlier answer. The cumulative shift can be kept below
a small fraction of $k$ for $\Theta(\sqrt k)$ batches.
After the queries are fixed, we choose a hidden $k$-set $O$.
In a neighborhood containing few queries we fit the counts
$|S\cap O|$ by a linear function. In a dense neighborhood we exclude
a representative set from $O$ and repeat the argument at a smaller
radius. The key step is to combine the resulting local functions while
preserving diminishing returns on the entire Boolean cube.

\subsection{Other related work}
Using the thresholding technique of Badanidiyuru and
Vondr\'ak~\cite{Badanidiyuru2014}, Feldman et al.~\cite{Feldman2023}
obtained an approximation ratio of $(1-1/e)(1-\varepsilon)$
with $\widetilde{O}(n^3/\varepsilon)$ value queries.
Ene and Nguyen~\cite{Ene2019} gave a nearly linear-time
algorithm based on the multilinear extension.
It achieves a $(1-1/e-\varepsilon)$-approximation using
$(1/\varepsilon)^{O(1/\varepsilon^4)}n\log n$ value queries.
Li et al.~\cite{Li2022} obtained a deterministic
$(1/2-\varepsilon)$-approximation under a knapsack constraint in
$O(n)$ queries for fixed $\varepsilon>0$.
The classical \emph{Greedy+Singleton} algorithm returns the better of
the density greedy solution and the best feasible singleton.
Baliga et al.~\cite{Baliga2026} established its tight approximation
ratio of $\beta^\star\approx 0.42944$.

For a cardinality constraint, Li et al.~\cite{Li2022} give a
deterministic $(1-1/e-\varepsilon)$-approximation in $O(n/\varepsilon)$
queries. For $k=o(n)$, Peng and Rubinstein~\cite[Theorem~3.9]{Peng2025}
show that even randomized algorithms need $\Omega(n/\log^2 n)$
queries to estimate the optimum within a fixed constant factor.
Theorem~\ref{thm:dql-lower} concerns deterministic algorithms
that return a feasible set at the exact ratio $1-1/e$.

For unit costs, iterating the one-step bound in the analysis of
Stochastic Greedy~\cite{Mirzasoleiman2015} gives
an expected approximation ratio of at least
$1-(1-(1-\varepsilon)/k)^k$ in $O(n\log(1/\varepsilon)+k)$ queries.
Taking $\varepsilon=1/(4k)$ gives $1-1/e$ in expectation with
$O(n\log(2k))$ queries, since
$(1-(1-\varepsilon)/k)^k=(1-1/(2k))^{2k}\le e^{-1}$.

\subsection{Organization}
Section~\ref{sec:prelim} introduces the notation and a constant-factor
estimate of the optimum. Sections~\ref{sec:cubic} and~\ref{sec:quadratic}
present the cubic- and quadratic-query algorithms, respectively.
Section~\ref{sec:dql-lower} proves the deterministic lower bound.
Section~\ref{sec:conclusion} discusses the remaining gap.
The appendices give the interpolation, hidden-set selection, and
extension arguments used in Section~\ref{sec:dql-lower}.

\section{Preliminaries}\label{sec:prelim}

The costs and budget are given explicitly. A value query specifies
any subset $S\subseteq V$ and returns the exact value $f(S)$.
A deterministic algorithm may choose each query as a function of all
previous answers. Its output must be feasible. Only value queries
are counted, with no restriction on computation between queries.

For $S\subseteq V$ and $i\in V\setminus S$, let
$\Delta_i(S)=f(S\cup\{i\})-f(S)$ denote the marginal gain
of adding $i$ to $S$.
We use the following equivalent definition of submodularity.

\begin{definition}
A set function $f:2^V\to\R$ is submodular if
\(
    \Delta_i(S)\ge\Delta_i(T)
\)
for all $S\subseteq T\subseteq V$ and $i\in V\setminus T$.
\end{definition}

Discard elements of cost greater than $B$ and include the set $Z$
of all zero-cost elements. On the remaining ground set we use
$g(S)=f(S\cup Z)-f(Z)$. This function is normalized, monotone and
submodular. Any approximation ratio for $g$ carries over to $f$ after
adding $Z$, since $f(Z)\ge0$. Elements with $g(\{i\})=0$ have zero
marginal gain everywhere and may be removed. This preprocessing takes
$O(n)$ queries. If no elements remain, return $Z$.
Reusing the original notation, we may therefore assume
$f(\emptyset)=0$, $0<c_i\le B$, and $f(\{i\})>0$ for every $i\in V$.

Let $O$ be an optimal solution. To set the scales in our enumeration
rule, we estimate $f(O)$ using Greedy+Singleton
(Algorithm~\ref{alg:greedy-singleton}). The following elementary
bound suffices for both algorithms.

\begin{algorithm}[t]
\caption{Greedy+Singleton}
\label{alg:greedy-singleton}
\begin{algorithmic}[1]
\Require Ground set $V$, objective $f$, costs $c$, and budget $B$
\State $S\gets\emptyset$
\While{there exists $i\in V\setminus S$ with $c(S)+c_i\le B$}
    \State $i\gets\arg\max_{j\in V\setminus S:\,
    c(S)+c_j\le B}\Delta_j(S)/c_j$
    \State $S\gets S\cup\{i\}$
\EndWhile
\State \Return a best set among $S$ and all singletons, together with its value $A$
\end{algorithmic}
\end{algorithm}

\begin{lemma}\label{lem:greedy-singleton}
Algorithm~\ref{alg:greedy-singleton} returns a value $A$
satisfying $\frac{1}{3}f(O)\le A\le f(O)$.
\end{lemma}

\begin{proof}
The upper bound follows from feasibility.
Let $S$ be the first set constructed by the greedy algorithm
for which some element
$z\in\arg\max_{i\in V\setminus S}\Delta_i(S)/c_i$
satisfies $c(S)+c_z>B$.
If no such set exists, then $A=f(O)$.

By the choice of $S$, each preceding greedy step selects
an element of maximum marginal density among all unselected
elements.
Since $z$ remains unselected, diminishing returns imply
that each element $i\in S$ was selected with marginal
density at least $\Delta_z(S)/c_z$.
Summing over all $i\in S$, we obtain
$f(S)\ge c(S)\Delta_z(S)/c_z$.
Since $c(S)+c_z>B$, by monotonicity and submodularity,
\[
    f(O)\le f(S)+\sum_{i\in O\setminus S}\Delta_i(S)
    \le f(S)+B\tfrac{\Delta_z(S)}{c_z}
    \le 2f(S)+\Delta_z(S)
    \le 2f(S)+f(\{z\})\le 3A.
\]
\end{proof}

\section{A Simple Greedy Algorithm}\label{sec:cubic}

In this section, we present a simple greedy algorithm
that achieves the optimal approximation ratio of $1-1/e$
using $O(n^3)$ value queries.
In their analysis of the non-monotone case, Chen et al.~\cite[proof of Lemma~30]{Chen2026} represent item costs by interval lengths
and use the lengths of overlaps to weight marginal densities.
Here we use intersections of intervals based on singleton values
to select pairs for enumeration.

Fix an arbitrary ordering of $V$ and index its elements
by $1,\ldots,n$ accordingly.
Place each element $i$ at $(i-\tfrac{1}{2})A/n$ in $[0,A]$
and assign it a scale $s_i=\max\{f(\{i\}),A/n\}$. We set $r=61/10$ to satisfy the inequalities required
in the subsequent approximation analysis.
For each element $i$, we construct a closed interval
$I_i\subseteq[0,A]$ containing its position and satisfying
$|I_i|=\min\{3rs_i,A\}$.
Such an interval can be obtained by centering it at
$(i-\tfrac{1}{2})A/n$ and shifting it inward if necessary
to keep it within $[0,A]$.
We enumerate all feasible sets $Y=\{i,j\}$ with
$1\le i\le j\le n$ and $I_i\cap I_j\neq\emptyset$.
In particular, all singletons are enumerated.
However, the number of enumerated sets may still be
$O(n^2)$ in the worst case.
For example, consider the modular function $f(S)=|S|$
with unit costs and budget $B=2$.
In this case, $A=2$ and $s_i=1$ for every $i\in V$.
Thus, all intervals coincide with $[0,A]$, and every
pair is enumerated.
To reduce the overall query complexity, we therefore
adapt the greedy extension to the scale of each
enumerated set.

For each enumerated set $\{i,j\}$, set the precision
$\delta=\max\{s_i,s_j\}/(4r)$.
Starting from $S=\{i,j\}$, we repeatedly add a feasible
element $x\in V\setminus S$ maximizing the truncated
density $\lfloor\min\{6A,(B-c(\{i,j\}))\Delta_x(S)/c_x\}/\delta\rfloor$
until no further element can be added.
To efficiently implement this greedy rule, we adopt
the idea of lazy evaluation~\cite{Minoux1978}.
By submodularity, the truncated density of each element
is nonincreasing as $S$ grows.
Thus, its previously computed value provides an upper
bound on its current value.
Since the truncated densities are integers between
$0$ and $K=\lfloor 6A/\delta\rfloor$, we maintain these
upper bounds using $K+1$ buckets.
We process the buckets in decreasing order.
Each reevaluation either adds an element to $S$ or
moves it to a lower bucket.
The detailed implementation is given in
Algorithm~\ref{alg:truncated-greedy}.

\begin{algorithm}[t]
\caption{Truncated Density Greedy}
\label{alg:truncated-greedy}
\begin{algorithmic}[1]
\Require An enumerated set $\{i,j\}$ and the value $A$.
\State $S\gets\{i,j\}$, $b\gets B-c(S)$,
       $\delta\gets\max\{s_i,s_j\}/(4r)$
\State $K\gets\lfloor 6A/\delta\rfloor$
\State $\mathcal{B}_K\gets V\setminus S$,
       $\mathcal{B}_h\gets\emptyset$ for $0\le h<K$
\For{$h=K,K-1,\ldots,0$}
    \While{$\mathcal{B}_h\neq\emptyset$}
        \State Remove an element $x$ from $\mathcal{B}_h$
        \If{$c(S)+c_x>B$}
            \State \textbf{continue}
        \EndIf
        \State Compute $\Delta_x(S)$
        \If{$\min\{6A,(B-c(\{i,j\}))\Delta_x(S)/c_x\}\ge h\delta$}
    \State $S\gets S\cup\{x\}$
\Else
    \State Insert $x$ into
    $\mathcal{B}_{\lfloor (B-c(\{i,j\}))\Delta_x(S)/(c_x\delta)\rfloor}$
\EndIf
    \EndWhile
\EndFor
\State \Return $S$
\end{algorithmic}
\end{algorithm}

We apply Algorithm~\ref{alg:truncated-greedy} to each
enumerated set and return the best solution among the
resulting solutions and the solution of value $A$ obtained
by \emph{Greedy+Singleton}.
All ties are broken deterministically.

Fix an optimal solution $O$. We consider the branch
starting from a maximum-value enumerated set $Y$
contained in $O$ with precision
$\delta=\max_{i\in Y}s_i/(4r)$.
Since all singletons are enumerated,
$f(\{i\})\le f(Y)$ for every $i\in O$.
Moreover, $A\le f(O)\le\sum_{i\in O}f(\{i\})\le nf(Y)$.
It follows that $s_i\le f(Y)$ for every $i\in O$
and hence $\delta\le f(Y)/(4r)$.
Fix an arbitrary ordering of $O$ with the elements
of $Y$ first. For each $i\in O$, let $O_{<i}$ denote
the set of elements preceding $i$ in this ordering.
We partition $O\setminus Y$ into
$H=\{i\in O\setminus Y:\Delta_i(O_{<i})>f(Y)/2\}$
and $R=O\setminus(Y\cup H)$.
Let $z$ be an element of maximum cost in $R$ and
let $c_2$ denote the second largest cost in $R$.
If $|R|<2$, we introduce dummy elements of zero cost
and zero marginal gain for the purpose of defining
$z$ and $c_2$.
In the analysis of Feldman et al.~\cite{Feldman2023},
enumerating all feasible pairs ensures that $H=\emptyset$.
Under our enumeration rule, $H$ may be nonempty.
Nevertheless, the following lemma shows that the
corresponding intervals are pairwise disjoint.

\begin{lemma}\label{lem:disjoint}
There exists an element $a\in Y$ with
$\Delta_a(O_{<a})\ge f(Y)/2$ such that the intervals
$I_i$ for $i\in H\cup\{a\}$ are pairwise disjoint.
\end{lemma}

\begin{proof}
Since $|Y|\le 2$ and
$\sum_{i\in Y}\Delta_i(O_{<i})=f(Y)$,
there exists an element $a\in Y$ satisfying
$\Delta_a(O_{<a})\ge f(Y)/2$.

Consider any two distinct elements $i,j\in H\cup\{a\}$.
Assume without loss of generality that $i$ precedes $j$.
By submodularity,
$f(\{i,j\})=f(\{i\})+\Delta_j(\{i\})
\ge\Delta_i(O_{<i})+\Delta_j(O_{<j})>f(Y)$,
where the last inequality follows since at least one
of $i$ and $j$ belongs to $H$.
Since $\{i,j\}\subseteq O$, the pair is feasible.
If $I_i\cap I_j\neq\emptyset$, then $\{i,j\}$ would
be enumerated, contradicting the maximality of $f(Y)$.
\end{proof}

We next bound the gap between an optimal solution
and the current greedy solution by relating the
marginal gains of the unselected optimal elements
to their contributions in the fixed ordering of $O$.

\begin{lemma}\label{lem:gap}
For any $S\subseteq V$, we have
$f(O)-f(S)\le\sum_{i\in O\setminus S}
\min\{\Delta_i(O_{<i}),\Delta_i(S)\}$.
\end{lemma}

\begin{proof}
By monotonicity, $f(O)-f(S)\le f(S\cup O)-f(S)$.
Adding the elements of $O\setminus S$ to $S$ in the
fixed order gives
$f(S\cup O)-f(S)=\sum_{i\in O\setminus S}
\Delta_i(S\cup O_{<i})$.
By submodularity,
$\Delta_i(S\cup O_{<i})\le
\min\{\Delta_i(O_{<i}),\Delta_i(S)\}$
for every $i\in O\setminus S$.
Summing over these elements proves the lemma.
\end{proof}

When an element $i\in H$ becomes infeasible, the
greedy rule provides no direct bound on $\Delta_i(S)$.
We therefore use Lemma~\ref{lem:disjoint} to bound
the total marginal contribution of the elements in $H$.

\begin{lemma}\label{lem:interval}
If $H\neq\emptyset$, then
$\frac{f(Y)}{2}+\sum_{i\in H}\Delta_i(O_{<i})
\le\frac{A}{3r}$.
\end{lemma}

\begin{proof}
Let $a$ be the element given by Lemma~\ref{lem:disjoint}.
Since $H\neq\emptyset$, there are at least two pairwise
disjoint intervals corresponding to $H\cup\{a\}$.
As all these intervals are contained in $[0,A]$,
none of them has length $A$.
Thus, for every $i\in H\cup\{a\}$, we have
$|I_i|=3rs_i\ge 3rf(\{i\})\ge 3r\Delta_i(O_{<i})$.

By Lemma~\ref{lem:disjoint},
$A\ge |I_a|+\sum_{i\in H}|I_i|
\ge 3r\bigl(\frac{f(Y)}{2}
+\sum_{i\in H}\Delta_i(O_{<i})\bigr)$.
Dividing both sides by $3r$ proves the lemma.
\end{proof}

Let $S_{\mathrm{out}}$ be the solution returned by our algorithm.
Suppose, towards a contradiction, that
$f(S_{\mathrm{out}})<(1-1/e)f(O)$.
Consider the sequence of solutions
$Y=S_0\subsetneq S_1\subsetneq\cdots\subsetneq S_\ell$
generated by truncated density greedy in the branch
starting from $Y$.
By monotonicity and the choice of $S_{\mathrm{out}}$, we have
$f(S_k)\le f(S_{\mathrm{out}})<(1-1/e)f(O)$ for every
$0\le k\le\ell$.

By the definition of $z$ and $c_2$, whenever
$c(S_k)<B-c_2$, every unselected element of
$R\setminus\{z\}$ remains feasible for addition.
We next show that the greedy sequence must reach
a solution of cost at least $B-c_2$.

\begin{lemma}\label{lem:prefix}
There exists a smallest index $m\ge 1$ such that
$c(S_m)\ge B-c_2$.
Moreover,
$\frac{B-c(Y)}{2}\le c(S_m)-c(Y)\le B-c(Y)$
and
$c(O\setminus(Y\cup\{z\}))\le c(S_m)-c(Y)$.
\end{lemma}

\begin{proof}
Suppose that $c(S_\ell)<B-c_2$.
Then every unselected element of $R\setminus\{z\}$
remains feasible for addition to $S_\ell$.
Since the algorithm terminates only when no further
element can be added, we have
$R\setminus\{z\}\subseteq S_\ell$.
Together with $Y\subseteq S_\ell$ and
Lemma~\ref{lem:gap}, this gives
$f(O)-f(S_\ell)\le
\frac{f(Y)}{2}+\sum_{i\in H}\Delta_i(O_{<i})$.

If $H=\emptyset$, the right-hand side is at most
$f(S_{\mathrm{out}})/2$.
Otherwise, Lemma~\ref{lem:interval} bounds it by
$A/(3r)\le f(S_{\mathrm{out}})/2$.
In either case, $f(O)\le f(S_\ell)+f(S_{\mathrm{out}})/2
\le 3f(S_{\mathrm{out}})/2$, contradicting
$f(S_{\mathrm{out}})<(1-1/e)f(O)$ since $1-1/e<2/3$.
Thus, such an index $m$ exists.

Since $f(Y)<f(O)$ and $Y\subseteq O$, the positivity of the costs
gives $c(Y)<B$. By feasibility of $O$ we also have
$2c_2\le c_z+c_2\le B-c(Y)$.
Hence $c(Y)<B-c_2$ and $m\ge 1$.
By the definition of $m$ and the feasibility of $S_m$,
we obtain
$\frac{B-c(Y)}{2}\le B-c(Y)-c_2
\le c(S_m)-c(Y)\le B-c(Y)$.
Finally, since $c_z\ge c_2$, we have
$c(O\setminus(Y\cup\{z\}))
\le B-c(Y)-c_z
\le B-c(Y)-c_2
\le c(S_m)-c(Y)$.
\end{proof}

For each $0\le k<m$, let $x_k$ be the element selected
at $S_k$, i.e., $S_{k+1}=S_k\cup\{x_k\}$.
By the definition of $m$, every unselected element of
$R\setminus\{z\}$ remains feasible at $S_k$.
However, some elements of $H$ may have become infeasible.
To account for the loss incurred by these elements,
define
\begin{equation*}
    L(S_k)=
    \sum_{\substack{i\in H\setminus S_k\\c(S_k)+c_i>B}}
    \left(
    \Delta_i(O_{<i})
    -\frac{f(O)c_i}{3(c(S_m)-c(Y))}
    \right)_+,
\end{equation*}
where $(t)_+=\max\{t,0\}$. We next relate the density of the selected element $x_k$
to the remaining gap $f(O)-f(S_k)$.
The main difficulty is to account for the loss from
infeasible elements and the additional error introduced
by truncating and rounding the densities.
The following lemma bounds these two sources of loss.

\begin{lemma}\label{lem:density}
For every $0\le k<m$, we have
\begin{equation}\label{eq:density}
    (c(S_m)-c(Y))\frac{\Delta_{x_k}(S_k)}{c_{x_k}}
    \ge f(O)-f(S_k)-\frac{f(Y)}{2}-L(S_k)-\delta.
\end{equation}
\end{lemma}

\begin{proof}
Fix $0\le k<m$ and let $\rho_k$ denote the maximum
marginal gain per unit cost among all feasible
unselected elements at $S_k$,
i.e., $\rho_k=\max\{\Delta_i(S_k)/c_i:
i\in V\setminus S_k,\ c(S_k)+c_i\le B\}$.
We first derive a lower bound on $\rho_k$ and then
account for the truncation and rounding of densities.

For every feasible unselected element $i\in O\setminus S_k$,
we have
$\min\{\Delta_i(O_{<i}),\Delta_i(S_k)\}
\le\Delta_i(S_k)\le c_i\rho_k$.
In particular, this holds for every unselected element
of $R\setminus\{z\}$.
The contribution of $z$ to the bound in
Lemma~\ref{lem:gap} is at most $f(Y)/2$ by the definition
of $R$.
Bounding the contribution of each $i\in H$ by
$\Delta_i(O_{<i})$, we obtain
\begin{align*}
    f(O)-f(S_k)
    &\le \frac{f(Y)}{2}
    +\sum_{i\in H}\Delta_i(O_{<i})
    +\rho_k c(R\setminus\{z\})\\
    &\le \frac{f(Y)}{2}
    +\sum_{i\in H}\Delta_i(O_{<i})
    +(c(S_m)-c(Y))\rho_k,
\end{align*}
where the last inequality follows from
Lemma~\ref{lem:prefix}.

Suppose first that $H\neq\emptyset$.
By Lemma~\ref{lem:interval} and our assumption that
$A,f(S_k)<(1-1/e)f(O)$, we have
\begin{align*}
    (c(S_m)-c(Y))\rho_k
    &\ge f(O)-f(S_k)-\frac{A}{3r}\\
    &> \left(\frac{1}{e}
    -\frac{1-1/e}{3r}\right)f(O)\\
    &\ge \frac{f(O)}{3},
\end{align*}
where the last inequality follows from
$r=61/10\ge(e-1)/(3-e)$.

We now refine the bound on the contribution of
each element in $H$.
For any $i\in H\setminus S_k$ with $c(S_k)+c_i>B$,
the above inequality implies
$c_i\rho_k\ge f(O)c_i/(3(c(S_m)-c(Y)))$.
Consequently,
\begin{align*}
    \Delta_i(O_{<i})
    &\le c_i\rho_k+
    \left(\Delta_i(O_{<i})-c_i\rho_k\right)_+\\
    &\le c_i\rho_k+
    \left(\Delta_i(O_{<i})
    -\frac{f(O)c_i}{3(c(S_m)-c(Y))}\right)_+.
\end{align*}
For every other unselected element of $H$, feasibility
gives $\Delta_i(S_k)\le c_i\rho_k$.

Applying Lemma~\ref{lem:gap} again and summing these
bounds over $O\setminus S_k$, we obtain
\begin{align*}
    f(O)-f(S_k)
    &\le \frac{f(Y)}{2}
    +\rho_k c(O\setminus(Y\cup\{z\}))+L(S_k)\\
    &\le \frac{f(Y)}{2}
    +(c(S_m)-c(Y))\rho_k+L(S_k),
\end{align*}
where the last inequality follows from
Lemma~\ref{lem:prefix}.
This inequality also holds when $H=\emptyset$,
in which case $L(S_k)=0$.
Therefore,
\begin{equation}\label{eq:maximum-density}
    (c(S_m)-c(Y))\rho_k
    \ge f(O)-f(S_k)-\frac{f(Y)}{2}-L(S_k).
\end{equation}

It remains to relate $\rho_k$ to the density of the
element $x_k$ selected by our algorithm.
Since $x_k$ maximizes the truncated density, we have
\[
    \left\lfloor
    \frac{\min\{6A,(B-c(Y))\Delta_{x_k}(S_k)/c_{x_k}\}}{\delta}
    \right\rfloor
    \ge
    \left\lfloor
    \frac{\min\{6A,(B-c(Y))\rho_k\}}{\delta}
    \right\rfloor.
\]
Using $t-1\le\lfloor t\rfloor\le t$, we obtain
$(B-c(Y))\Delta_{x_k}(S_k)/c_{x_k}
\ge\min\{6A,(B-c(Y))\rho_k\}-\delta$.
Multiplying both sides by $(c(S_m)-c(Y))/(B-c(Y))$
and applying Lemma~\ref{lem:prefix} gives
\begin{align*}
    (c(S_m)-c(Y))\frac{\Delta_{x_k}(S_k)}{c_{x_k}}
    &\ge \min\left\{
    \frac{6A(c(S_m)-c(Y))}{B-c(Y)},
    (c(S_m)-c(Y))\rho_k
    \right\}-\delta.
\end{align*}
Since $c(S_m)-c(Y)\ge (B-c(Y))/2$ and $A\ge f(O)/3$,
we have $6A(c(S_m)-c(Y))/(B-c(Y))\ge 3A\ge f(O)$.
Combining this with \eqref{eq:maximum-density} yields
\eqref{eq:density}.
\end{proof}

Lemma~\ref{lem:density} provides a recurrence for the
value of the greedy solution.
To establish the desired approximation guarantee,
it remains to bound the cumulative loss incurred by
the elements of $H$.
The key observation is that once an element becomes
infeasible, the total cost of all subsequently selected
elements is smaller than its cost.
We can now bound both the approximation ratio and the number of queries.

\begin{theorem}\label{thm:greedy}
Let $V$ be a ground set of $n$ elements and let
$f:2^V\to\R_{\ge 0}$ be a monotone submodular function
given by a value oracle.
Each element $i\in V$ has a nonnegative cost $c_i$.
For a budget $B>0$, let $O$ be an optimal solution to
\[
    \max\left\{f(S):S\subseteq V,\;
    \sum_{i\in S}c_i\le B\right\}.
\]
Our deterministic greedy algorithm returns a feasible
solution $S_{\mathrm{out}}$ satisfying
\[
    f(S_{\mathrm{out}})\ge (1-1/e)f(O)
\]
using $O(n^3)$ value queries.
\end{theorem}

\begin{proof}

\emph{Approximation guarantee.}
For each $0\le k<m$, let
$\lambda_k=c_{x_k}/(c(S_m)-c(Y))$.
Since $f(S_{k+1})-f(S_k)=\Delta_{x_k}(S_k)$,
multiplying \eqref{eq:density} by $\lambda_k$
and applying the resulting recurrence repeatedly
from $S_0=Y$ to $S_m$ gives
\[
f(S_m)\ge f(Y)+\left(1-\prod_{k=0}^{m-1}(1-\lambda_k)\right)\left(f(O)-\frac{3f(Y)}{2}-\delta\right)-\sum_{k=0}^{m-1}\lambda_k L(S_k)\prod_{j=k+1}^{m-1}(1-\lambda_j).
\]

Since $\sum_{k=0}^{m-1}\lambda_k=1$, we have
$\prod_{k=0}^{m-1}(1-\lambda_k)
\le\exp(-\sum_{k=0}^{m-1}\lambda_k)=1/e$.
Moreover, $\delta\le f(Y)/(4r)$ and
$f(Y)<(1-1/e)f(O)$ imply
$f(O)-3f(Y)/2-\delta>0$,
where we use $(3/2+1/(4r))(1-1/e)<1$.
Together with $0\le\lambda_k\le 1$ and $L(S_k)\ge 0$,
this yields
\begin{align}
    f(S_m)
    &\ge f(Y)+\left(1-\frac{1}{e}\right)
    \left(f(O)-\frac{3f(Y)}{2}-\delta\right)
    -\sum_{k=0}^{m-1}\lambda_k L(S_k)\notag\\
    &=\left(1-\frac{1}{e}\right)f(O)
    +\frac{3-e}{2e}f(Y)
    -\left(1-\frac{1}{e}\right)\delta
    -\sum_{k=0}^{m-1}\lambda_k L(S_k).
    \label{eq:greedy-value}
\end{align}

It remains to bound the cumulative loss
$\sum_{k=0}^{m-1}\lambda_k L(S_k)$.
For each $i\in H$ that becomes infeasible before
step $m$, let $k_i$ be the smallest index such that
$i\notin S_{k_i}$ and $c(S_{k_i})+c_i>B$.
Since $S_m$ is feasible, the total cost of the
elements selected thereafter satisfies
$\sum_{k=k_i}^{m-1}c_{x_k}
=c(S_m)-c(S_{k_i})
\le B-c(S_{k_i})<c_i$.
Hence, the contribution of $i$ to the cumulative
loss is at most
\[
    \frac{c_i}{c(S_m)-c(Y)}
    \left(
    \Delta_i(O_{<i})
    -\frac{f(O)c_i}{3(c(S_m)-c(Y))}
    \right)_+
    \le \frac{3(\Delta_i(O_{<i}))^2}{4f(O)},
\]
Clearly, the same bound holds for elements that
never become infeasible.

By submodularity and the choice of $Y$, we have
$\Delta_i(O_{<i})\le f(\{i\})\le f(Y)$
for every $i\in H$.
Summing over all elements in $H$ gives
\begin{align*}
    \sum_{k=0}^{m-1}\lambda_k L(S_k)
    &\le \frac{3}{4f(O)}
    \sum_{i\in H}(\Delta_i(O_{<i}))^2\\
    &\le \frac{3f(Y)}{4f(O)}
    \sum_{i\in H}\Delta_i(O_{<i})\\
    &\le \frac{Af(Y)}{4rf(O)}
    \le \left(1-\frac{1}{e}\right)\frac{f(Y)}{4r},
\end{align*}
where the last two inequalities follow from
Lemma~\ref{lem:interval} (the sum vanishes if $H=\emptyset$) and
$A\le f(S_{\mathrm{out}})<(1-1/e)f(O)$,
respectively.

Substituting this bound and $\delta\le f(Y)/(4r)$
into \eqref{eq:greedy-value}, we obtain
\begin{align*}
    f(S_m)
    &\ge \left(1-\frac{1}{e}\right)f(O)
    +\frac{3-e}{2e}f(Y)
    -\left(1-\frac{1}{e}\right)\frac{f(Y)}{2r}\\
    &=\left(1-\frac{1}{e}\right)f(O)
    +\frac{1}{2e}\left(3-e-\frac{e-1}{r}\right)f(Y)\\
    &\ge \left(1-\frac{1}{e}\right)f(O),
\end{align*}
where the last inequality follows from
$r=61/10\ge(e-1)/(3-e)$.
Since $f(S_{\mathrm{out}})\ge f(S_m)$,
this contradicts our assumption and establishes
the approximation guarantee.

\emph{Query complexity.}
The initial solution obtained by \emph{Greedy+Singleton}
requires $O(n^2)$ value queries.
Once the singleton values are known, the intervals
can be constructed and their intersections determined
without additional value queries.

Consider a branch starting from $\{i,j\}$.
By submodularity, the truncated density of each element
is nonincreasing throughout the greedy extension.
Thus, its bucket index always provides an upper bound
on its current truncated density.
Each reevaluation either selects the element or moves
it to a strictly lower bucket.
Since all elements are initially placed in bucket
$K=\lfloor 6A/\delta\rfloor$, each element is evaluated
at most $K+1$ times.
Hence, Algorithm~\ref{alg:truncated-greedy} requires
$O(n(K+1))$ value queries in this branch.

We charge each enumerated set $\{i,j\}$ to the element
of larger scale, breaking ties arbitrarily.
Fix an element $i$ and consider any set $\{i,j\}$
charged to $i$.
Since $s_j\le s_i$ and $I_i\cap I_j\neq\emptyset$,
the distance between the positions of $i$ and $j$
satisfies
\[
    |i-j|\frac{A}{n}
    \le |I_i|+|I_j|
    \le 3rs_i+3rs_j
    \le 6rs_i.
\]
It follows that at most
$2\lfloor 6rns_i/A\rfloor+1=O(ns_i/A)$
enumerated sets are charged to $i$,
where we use $s_i\ge A/n$ and the fact that $r$
is a constant.

For each such set, we have $\delta=s_i/(4r)$ and
hence $K=\lfloor 24rA/s_i\rfloor$.
Since $s_i\le A$, the corresponding greedy extension
requires $O(nA/s_i)$ value queries.
Therefore, the total number of value queries charged
to $i$ is at most
\[
    O\left(\frac{ns_i}{A}\right)
    \cdot O\left(\frac{nA}{s_i}\right)=O(n^2).
\]
Summing over all $n$ elements yields an overall query
complexity of $O(n^3)$.
\end{proof}

\section{A Quadratic-Query Greedy Algorithm}\label{sec:quadratic}

The algorithm in Section~\ref{sec:cubic} may enumerate $O(n^2)$
feasible pairs.
In this section, we enumerate only singletons and reduce
the query complexity to $O(n^2)$ while retaining the
optimal approximation ratio of $1-1/e$.

As in Section~\ref{sec:cubic}, we first apply \emph{Greedy+Singleton}
and retain a solution of value $A$.
For every $a\in V$ with $f(\{a\})\ge10^{-5}A$ and $c_a<B$,
we apply a constant number of greedy extensions to $\{a\}$.
If $n>10^5$, we also start from $\emptyset$.
To see why we consider these two cases, let $a$ be an
element of maximum singleton value in $O$.
If $f(\{a\})\ge10^{-5}f(O)$, then $f(\{a\})\ge10^{-5}A$
by Lemma~\ref{lem:greedy-singleton}.
Otherwise, $f(O)\le\sum_{i\in O}f(\{i\})\le nf(\{a\})$
implies $n>10^5$.

For a starting set $Y$, we use truncated density greedy
as in Algorithm~\ref{alg:truncated-greedy}, with the
truncation threshold increased from $6A$ to $30000A$.
Writing the scaled marginal density as
$\Delta_i(S)/(c_i/(B-c(Y)))$, we replace the denominator
by $1-e^{-c_i/(B-c(Y))}$ in the second rule, which we
call \emph{modified density greedy}.
Specifically, the two rules repeatedly select a feasible
element $i\in V\setminus S$ maximizing, respectively,
\begin{equation}\label{eq:q-scores}
    \left\lfloor\frac{1}{\delta}
    \min\left\{30000A,\frac{(B-c(Y))\Delta_i(S)}{c_i}\right\}
    \right\rfloor
    \quad\text{and}\quad
    \left\lfloor\frac{1}{\delta}
    \min\left\{30000A,\frac{\Delta_i(S)}
    {1-e^{-c_i/(B-c(Y))}}\right\}\right\rfloor.
\end{equation}
We stop when no further element can be added and use
the same fixed ordering of $V$ to break ties throughout.
Algorithm~\ref{alg:quadratic} gives the details.

\begin{algorithm}[t]
\caption{A Quadratic-Query Greedy Algorithm}
\label{alg:quadratic}
\begin{algorithmic}[1]
\Require Ground set $V$, objective $f$, costs $c$, and budget $B$
\State Run Algorithm~\ref{alg:greedy-singleton} and retain a solution of value $A$
\ForAll{$a\in V$ with $f(\{a\})\ge10^{-5}A$ and $c_a<B$}
    \State $Y\gets\{a\}$, $\delta\gets10^{-5}f(\{a\})$
    \State Apply modified density greedy to $Y$
    \State Generate $Y=S_0\subsetneq\cdots\subsetneq S_\ell$
           by truncated density greedy
    \State Consider augmenting each of $S_0,\ldots,S_\ell$
    \ForAll{$0\le k<\ell$ with $c(S_{k+1})-c(S_k)>0.15(B-c_a)$}
        \State Extend $S_k$ by truncated density greedy
               using only elements of cost at most $0.15(B-c_a)$
        \State Consider augmenting each set in this extension
    \EndFor
\EndFor
\If{$n>10^5$}
    \State $Y\gets\emptyset$
    \State Discard elements of cost greater than $10^{-4}B$
           for the remaining extensions
    \ForAll{$s=10^{-4}B,\,10^{-4}B/1.01,\ldots$ down to and including the first $s\le B/(4n)$}
        \State $\delta\gets10^{-3}As/B$
        \Repeat
            \State Apply modified density greedy to $Y$ with
                   the additional gains in~\eqref{eq:q-bonus}
            \State Let $S_k$ be the last set in this extension with $c(S_k)\le B/10$
            \If{$S_k$ contains at least $\lceil10^{-4}B/s\rceil$
                 elements of cost at least $s$}
                \State Discard the first $\lceil10^{-4}B/s\rceil$
                       such elements in the order of selection
            \EndIf
        \Until{no element is discarded in the current extension}
    \EndFor
\EndIf
\State \Return a set $S_{\mathrm{out}}$ of maximum value
       under $f$ among all solutions obtained
\end{algorithmic}
\end{algorithm}

\subsection{Greedy extensions starting from a singleton}

Consider an enumerated singleton $Y=\{a\}$.
For each set $S_k$ generated by truncated density greedy,
we also consider adding a feasible element of maximum
marginal gain, if one exists, as in Greedy$^+$~\cite{Yaroslavtsev2020}.
We refer to this operation as \emph{augmentation}.
The augmented set is considered only for the final output.
As shown in the proof of Theorem~\ref{thm:quadratic}, one extra query
per candidate element suffices for the entire extension.

Whenever truncated density greedy is about to select an
element of cost greater than $0.15(B-c_a)$, we also
extend the current set using only elements of cost at most
$0.15(B-c_a)$.
We keep $Y$ and $\delta$ unchanged in~\eqref{eq:q-scores}.
The restriction applies only to greedy selections.
All feasible elements are still considered for augmentation.

\begin{lemma}\label{lem:q-restriction}
For each enumerated singleton, Algorithm~\ref{alg:quadratic}
performs at most six restricted extensions.
Moreover, imposing the restriction at any step of truncated
density greedy yields a sequence of sets already considered
by the algorithm.
\end{lemma}

\begin{proof}
The total cost of the elements added to $\{a\}$ is at
most $B-c_a$, so at most six of them have cost greater
than $0.15(B-c_a)$.
Suppose that we impose the restriction at $S_k$.
Let $j\ge k$ be the first index with
$c(S_{j+1})-c(S_j)>0.15(B-c_a)$.
By the fixed tie-breaking rule, the selections up to $S_j$
remain unchanged.
From $S_j$ on, the two restricted extensions coincide.
If no such $j$ exists, the restriction has no effect.
\end{proof}

Suppose, towards a contradiction, that
$f(S_{\mathrm{out}})<(1-1/e)f(O)$.
Then $f(O)-f(S_k)>f(O)/e$ for every greedy set $S_k$.
Moreover, for each set $S_k$ considered for augmentation,
\begin{equation}\label{eq:q-augment}
    \Delta_i(S_k)<f(O)-f(S_k)-\frac{f(O)}e
    \qquad\text{for all }i\in V\setminus S_k
    \text{ with }c(S_k)+c_i\le B.
\end{equation}
For the rest of this subsection, let $a$ be an element of
maximum singleton value in $O$, assume that
$f(\{a\})\ge10^{-5}f(O)$ and consider the extensions
from $\{a\}$.
If $|O|\le2$, either the best singleton or an augmentation
of $\{a\}$ is optimal.
Thus, $|O|\ge3$ and $c_a<B$.
Index the elements of $O\setminus\{a\}$ in nonincreasing
order of cost, so that $c_1\ge c_2\ge\cdots$.
As in Section~\ref{sec:cubic}, let $x_k$ be the element added to
$S_k$, i.e., $S_{k+1}=S_k\cup\{x_k\}$.
In bounds on the gap, elements already selected contribute zero.

\medskip
\noindent\emph{Modified density greedy.}
The choice of the denominator in~\eqref{eq:q-scores}
allows us to compare the decrease in the gap
$f(O)-f(S_k)$ with an exponential function of the
cost incurred.
For $0\le t\le c_{x_k}$, we assign the first $t$ units
of cost of step $k$ a gain of
\[
    \Delta_{x_k}(S_k)
    \frac{1-e^{-t/(B-c_a)}}{1-e^{-c_{x_k}/(B-c_a)}}.
\]
This interpolation agrees with the actual gains at the
ends of each step.
After termination we keep the gap constant.

Throughout this section, $\rho_k$ denotes the maximum
marginal density before truncation and rounding among
the elements eligible for the current greedy step at $S_k$.
For modified density greedy starting from $\{a\}$, we have
\[
    \rho_k=\max_{\substack{i\in V\setminus S_k\\c(S_k)+c_i\le B}}
    \frac{\Delta_i(S_k)}
    {(B-c_a)(1-e^{-c_i/(B-c_a)})}.
\]
We take the maximum over an empty set to be zero.
Suppose that we bound the total marginal gain of some
elements in $O\setminus S_k$ by $x$, and that all other
elements in $O\setminus S_k$ remain feasible.
If the sum of $(B-c_a)(1-e^{-c_i/(B-c_a)})$ over the
latter elements is at most $W$, then submodularity gives
$f(O)-f(S_k)\le x+W\rho_k$.
We may split an element between the two bounds, counting
its marginal gain and modified cost proportionally.

For $10^{-4}(B-c_a)\le W\le B-c_a$, it follows from
\eqref{eq:q-scores} that
\begin{equation}\label{eq:q-comparison}
 f(O)-f(S_k)\le x+\frac{W}{B-c_a}
 \left(\frac{\Delta_{x_k}(S_k)}{1-e^{-c_{x_k}/(B-c_a)}}+\delta\right),
\end{equation}
since $30000AW/(B-c_a)\ge f(O)$ by
Lemma~\ref{lem:greedy-singleton}.
By the interpolation above, the gap plus $W$ times its
derivative with respect to cost is at most
$x+W\delta/(B-c_a)$ throughout the step.
Indeed, this sum is nonincreasing within the step since
$W\le B-c_a$, and~\eqref{eq:q-comparison} gives the
bound at its beginning.
After termination the same inequality holds whenever
the comparison applies, since the gap is then at most $x$.
If the same bounds hold for the first $t$ units of cost
after selecting $a$, integration with the factor $e^{t/W}$
bounds the gap at that point by
\begin{equation}\label{eq:q-forward}
    x+\bigl(f(O)-f(\{a\})-x\bigr)e^{-t/W}+\delta.
\end{equation}

We next derive a lower bound on the cost required to
decrease the gap to a given value.
For this purpose, we take
\[
    W=B-c_a-\sum_{i\in O\setminus\{a\}}
    \left(c_i-(B-c_a)(1-e^{-c_i/(B-c_a)})\right).
\]
Since $x-1+e^{-x}$ is convex and vanishes at zero,
\[
    (1-1/e)(B-c_a)\le W\le B-c_a,\qquad
    \sum_{i\in O\setminus\{a\}}(B-c_a)(1-e^{-c_i/(B-c_a)})\le W.
\]

\begin{lemma}\label{lem:q-comparison}
Suppose that after an additional cost of $t$ the gap
is at most $T+\delta$, where $T\ge f(O)/e$.
If $f(\{a\})\le f(O)/(2e)$, then
\begin{equation}\label{eq:q-test}
    t+W\log\frac{eT}{f(O)}
    +\frac{e f(\{a\})}{f(O)}
        \int_0^{f(O)/(e f(\{a\}))}c_{\lceil x\rceil}\,dx
    \ge (B-c_a)\left(1-\frac{20\delta}{f(O)}\right).
\end{equation}
If $f(O)/(2e)<f(\{a\})\le0.208f(O)$ and
$t\le B-c_a-c_1$, the same inequality holds with the
third term replaced by $(c_1+c_2)/2$.
\end{lemma}

\begin{proof}
The integral in~\eqref{eq:q-test} sums the costs of
the first $f(O)/(e f(\{a\}))$ elements, counting
only the required fraction of the last element.
At zero we take the right limit of the integrand.
There are enough elements since
$(|O|-1)f(\{a\})\ge f(O)-f(\{a\})$.
Consider first the case $f(\{a\})\le f(O)/(2e)$.
Until the last of these elements becomes infeasible,
each infeasible element contributes at most $f(\{a\})$
to the gap.
To apply~\eqref{eq:q-comparison}, we therefore use $W$
as the cost bound and add $f(\{a\})$ to the other
bound whenever the additional cost passes $B-c_a-c_i$.
The comparison remains valid within a step crossing
such a point, since this only increases the upper bound.

Integrating backwards from the last such point with
the same integrating factor and using the fact that the
gap exceeds $f(O)/e$, we obtain
\begin{align*}
    T+5\delta
    &\ge f(\{a\})\int_0^{f(O)/(e f(\{a\}))}
    \exp\left(\frac{(B-c_a-c_{\lceil x\rceil}-t)_+}{W}\right)\,dx\\
    &\ge\frac{f(O)}e
    \exp\left(\frac{B-c_a-t}{W}
    -\frac{e f(\{a\})}{Wf(O)}
    \int_0^{f(O)/(e f(\{a\}))}c_{\lceil x\rceil}\,dx\right).
\end{align*}
Indeed, the contribution of each full element is
$f(\{a\})$ multiplied by the exponential factor up
to the point at which it becomes infeasible.
The remaining fraction accounts for the difference
between $f(O)/e$ and the sum of the full contributions.
The accumulated rounding error is at most
$\delta W(e^{(B-c_a)/W}-1)/(B-c_a)<4\delta$.
If $t$ is already beyond the last point, the first
inequality follows directly from $T\ge f(O)/e$.
The second inequality follows from Jensen's inequality.

Now suppose $f(O)/(2e)<f(\{a\})\le0.208f(O)$.
All unselected elements of $O$ are feasible up to an
additional cost of $B-c_a-c_1$.
Applying~\eqref{eq:q-forward} with $x=0$ and cost bound
$W$ gives
\[
    \frac{B-c_a-c_1}{W}
    \le\log\frac{f(O)-f(\{a\})}{f(O)/e-\delta}
    <2\left(1-\frac{e f(\{a\})}{f(O)}\right).
\]
Until the additional cost reaches $B-c_a-c_2$, we may
bound the gain of the most expensive element by $f(\{a\})$.
By the preceding inequality, the total cost of the other
elements is at most $2W(1-e f(\{a\})/f(O))$.
This bound applies also at the beginning of a step
crossing $B-c_a-c_1$.
Integrating backwards over the interval of length $c_1-c_2$
gives, before subtracting the rounding error, a lower
bound on the gap at additional cost $B-c_a-c_1$ of
\[
    f(\{a\})+
    \left(\frac{f(O)}e-f(\{a\})\right)
    \exp\left(\frac{c_1-c_2}{2W(1-e f(\{a\})/f(O))}\right)
    \ge\frac{f(O)}e e^{(c_1-c_2)/(2W)},
\]
where the inequality follows from convexity.
Integrating back to $t$ with cost bound $W$ yields
\[
    T+7\delta\ge\frac{f(O)}e
    \exp\left(\frac{B-c_a-t-(c_1+c_2)/2}{W}\right).
\]
Here both cost bounds are at least $0.54(B-c_a)$,
so the total rounding error in the two integrations
is at most $\delta(e^{1/0.54}-1)<6\delta$.
In both cases, taking logarithms and using
$\log(1+7\delta/T)\le7e\delta/f(O)$ proves the lemma.
\end{proof}

\begin{lemma}\label{lem:q-modified}
Suppose that $f(\{a\})\ge10^{-5}f(O)$ and
$f(S_{\mathrm{out}})<(1-1/e)f(O)$.
Then $f(\{a\})>0.175f(O)$.
Moreover, if $f(\{a\})\le0.208f(O)$,
then $c_3<0.15(B-c_a)$.
\end{lemma}

\begin{proof}
\emph{Case 1. $f(\{a\})\le0.14f(O)$.}
In~\eqref{eq:q-forward}, bound the gain of the first
$f(O)/(e f(\{a\}))$ elements by $f(O)/e$, using the
same convention for the last element as in the proof of
Lemma~\ref{lem:q-comparison}.
The remaining elements have total cost at most
\[
    B-c_a-\int_0^{f(O)/(e f(\{a\}))}c_{\lceil x\rceil}\,dx.
\]
Increase this bound by $10^{-4}(B-c_a)$ and take its
minimum with $B-c_a$ to account for truncation.
After an additional cost of $2e f(\{a\})/(3f(O))$
times the resulting bound, the gap is at most $T+\delta$,
where
\[
    T=\frac{f(O)}e+
    \left(f(O)-f(\{a\})-\frac{f(O)}e\right)
    e^{-2e f(\{a\})/(3f(O))}.
\]
Indeed, each element with a remaining contribution has
cost at most $e f(\{a\})(B-c_a)/f(O)$, and hence remains
feasible up to this point.

By convexity of $x-1+e^{-x}$ and the inequality
$x-1+e^{-x}\ge x^2(1-x/3)/2$ for $0\le x\le1$,
applying Jensen's inequality to the first $f(O)/(e f(\{a\}))$
elements, counting the last one fractionally, gives
\[
    1-\frac{W}{B-c_a}
    \ge\frac{e f(\{a\})}{2f(O)}
    \left(1-\frac{e f(\{a\})}{3f(O)}\right)
    \left(\int_0^{f(O)/(e f(\{a\}))}
           \frac{c_{\lceil x\rceil}}{B-c_a}\,dx\right)^2.
\]
Substituting these bounds into~\eqref{eq:q-test},
dividing by $(B-c_a)e f(\{a\})/f(O)$ and maximizing
the resulting quadratic in the last integral, we obtain
\[
    -\frac{20\delta}{e f(\{a\})}
    \le
    \frac{f(O)}{e f(\{a\})}\left(\log\frac{eT}{f(O)}-1\right)
    +\frac{2(1+10^{-4})}{3}
    +\frac{1}{18\bigl(1-e f(\{a\})/(3f(O))\bigr)
                 \log(eT/f(O))}
    <-0.0008.
\]
For the last inequality, observe that
$\log(1+(e-1-x)e^{-2x/3})$ is decreasing and convex
on $[0,0.14e]$ and equals $1$ at zero.
Thus, the upper bound is maximized at
$f(\{a\})=0.14f(O)$.
This contradicts $\delta=10^{-5}f(\{a\})$.

\emph{Case 2. $0.14f(O)\le f(\{a\})\le0.175f(O)$,
or $0.175f(O)<f(\{a\})\le0.208f(O)$ and
$c_3\ge0.15(B-c_a)$.}
We now bound the marginal gains of the two most
expensive elements by $2f(\{a\})$ in total.
The sum of $(B-c_a)(1-e^{-c_i/(B-c_a)})$ over the
remaining elements is at most
\[
    B-c_a-c_1-c_2-c_3+(B-c_a)(1-e^{-c_3/(B-c_a)}).
\]
As in Case~1, increase this bound by $10^{-4}(B-c_a)$
and take its minimum with $B-c_a$.
Apply~\eqref{eq:q-forward} at a fraction $t$ of this
cost bound, taking $t=0.27$ if $f(\{a\})\le0.16f(O)$
and $t=0.34$ otherwise.
The gap is then at most $T+\delta$, where
\[
    T=2f(\{a\})+(f(O)-3f(\{a\}))e^{-t}.
\]
The remaining elements are feasible up to this point
since $c_3\le(B-c_a)/3$.
If $f(\{a\})>f(O)/(2e)$, the additional cost is at most
$0.34(0.70+10^{-4})(B-c_a)<B-c_a-c_1$,
as $c_2,c_3\ge0.15(B-c_a)$.

First suppose that $f(\{a\})\le f(O)/(2e)$.
The third term of~\eqref{eq:q-test} equals
\[
    \frac{e f(\{a\})}{f(O)}(c_1+c_2)
    +\left(1-\frac{2e f(\{a\})}{f(O)}\right)c_3.
\]
Substituting into~\eqref{eq:q-test} and retaining only
the first three terms of the sum defining $W$, we obtain
\begin{align}
    -\frac{20\delta}{f(O)}
    \le{}& (1+10^{-4})t+\log\frac{eT}{f(O)}-1\notag\\
    &+2\max_{x\ge0}\left\{
       \left(\frac{e f(\{a\})}{f(O)}-t\right)x
       -\log\frac{eT}{f(O)}(x-1+e^{-x})\right\}\notag\\
    &+\max_{x\ge c_3/(B-c_a)}\left\{
       \left(1-\frac{2e f(\{a\})}{f(O)}\right)x
       -\left(t+\log\frac{eT}{f(O)}\right)(x-1+e^{-x})
       \right\}. \label{eq:q-middle}
\end{align}
Here the first maximum bounds the contributions of
$c_1/(B-c_a)$ and $c_2/(B-c_a)$ separately.
In the last maximum we relax the lower bound on $x$
to $0.15$ when $f(\{a\})>0.175f(O)$ and to zero otherwise.

We show that the right-hand side of~\eqref{eq:q-middle} is less than $-0.0007$.
Consider the three intervals
$[0.14,0.16]$, $[0.16,0.175]$ and $(0.175,1/(2e)]$
for $f(\{a\})/f(O)$.
Before maximizing, replace $\log(eT/f(O))$ by its
tangent at the midpoint of the corresponding interval.
This gives an upper bound since the logarithm is concave
and its coefficient at the actual costs is nonnegative.
For fixed costs, the resulting expression is affine in
$f(\{a\})/f(O)$, so it suffices to check the endpoints.
At each endpoint, both maxima are attained at the lower
endpoint of their domain or where the derivative vanishes.
Substitution gives upper bounds of $-0.0023$, $-0.00075$
and $-0.00085$, respectively.
At the common endpoint $0.16$ the second interval uses
the right-hand limit.
For $f(O)/(2e)<f(\{a\})\le0.208f(O)$, the third term of
\eqref{eq:q-test} is $(c_1+c_2)/2$ and $T$ decreases
with $f(\{a\})$.
Hence the bound at $1/(2e)$ still applies.
This contradicts $\delta=10^{-5}f(\{a\})$.
\end{proof}

\medskip
\noindent\emph{Truncated density greedy with augmentation.}
We now consider the other extension from $\{a\}$.
In this extension, $\rho_k$ denotes the maximum ordinary
marginal density among the feasible unselected elements
at $S_k$, i.e.,
\[
    \rho_k=\max_{\substack{i\in V\setminus S_k\\
             c(S_k)+c_i\le B}}\frac{\Delta_i(S_k)}{c_i}.
\]
In the next two inequalities we omit terms with denominator
$B-c_a-c_1-c_2$ when it is zero.
By submodularity and~\eqref{eq:q-augment}, whenever
$c(S_k)<B-c_1$, we have
\begin{equation}\label{eq:q-first}
    \rho_k\ge\max\left\{
    \frac{f(O)-f(S_k)}{B-c_a},\,
    \frac{\max\{f(O)-f(S_k)-f(\{a\}),f(O)/e\}}{B-c_a-c_1},\,
    \frac{f(O)-f(S_k)-2f(\{a\})}{B-c_a-c_1-c_2}
    \right\}.
\end{equation}
Indeed, the three bounds follow by considering separately
the marginal gains of zero, one and two most expensive
elements of $O\setminus\{a\}$, respectively.
For $B-c_1\le c(S_k)<B-c_2$, only the most expensive
element may be infeasible.
Applying~\eqref{eq:q-augment} to the second most expensive
element gives
\begin{equation}\label{eq:q-second}
    \rho_k\ge\max\left\{
    \frac{f(O)-f(S_k)-f(\{a\})}{B-c_a-c_1},\,
    \frac{f(O)-f(S_k)-2f(\{a\})}{B-c_a-c_1-c_2},\,
    \frac{f(O)/e-f(\{a\})}{B-c_a-c_1-c_2}
    \right\}.
\end{equation}
The bounds involving $B-c_a-c_1-c_2$ will
only be used when $f(\{a\})<0.24f(O)$.
In this case $|O|\ge5$ by submodularity, so the
denominator is positive.

We first explain how to bound the cost of the selected
elements using~\eqref{eq:q-first} and~\eqref{eq:q-second}.
Whenever $(B-c_a)\rho_k\ge0.12f(O)$, by
\eqref{eq:q-scores}, $30000A\ge10^4f(O)$ and
$\delta\le10^{-5}f(O)$, we have
\begin{equation}\label{eq:q-cost}
    (1-10^{-4})c_{x_k}
    \le\int_{f(O)-f(S_{k+1})}^{f(O)-f(S_k)}
    \max\left\{\frac{B-c_a}{10^4f(O)},\frac{1}{\rho_k}\right\}\,dt.
\end{equation}
Since the bounds on $\rho_k$ are nondecreasing in
$f(O)-f(S_k)$, we may replace $\rho_k$ in the integral
by any positive lower bound of this form evaluated at $t$.
Summing over consecutive steps, the total loss from
truncation is at most $10^{-4}(B-c_a)$.
This argument also applies to a fraction of a step
if the cost and gain are split in the same proportion.

\begin{lemma}\label{lem:q-ordinary}
Suppose that $f(\{a\})>0.175f(O)$ and
$f(S_{\mathrm{out}})<(1-1/e)f(O)$.
Then
\[
    f(\{a\})<0.24f(O)
    \quad\text{and}\quad
    \frac{c_1+c_2}{2(B-c_a)}>
    \frac{f(\{a\})}{f(O)-f(\{a\})}.
\]
\end{lemma}

\begin{proof}
Suppose first that $B-c_a-c_1<0.05(B-c_a)$.
By augmentation at $\{a\}$ and diminishing returns,
the most expensive element has marginal gain at most
$\min\{f(\{a\}),(1-1/e)f(O)-f(\{a\})\}
\le(1-1/e)f(O)/2$.
Up to cost $B-c_2$, all other unselected elements of
$O$ remain feasible and their total cost is less than
$0.05(B-c_a)$.
Hence $(B-c_a)\rho_k\ge(f(O)/e-(1-1/e)f(O)/2)/0.05
>1.03f(O)$.
Since $B-c_a-c_2>0.95(B-c_a)$, the total gain exceeds
$0.95(1.03-10^{-5})f(O)$, a contradiction.

Thus $B-c_a-c_1\ge0.05(B-c_a)$.
If $f(\{a\})\ge0.24f(O)$, we use the second bound
in~\eqref{eq:q-first} until the cost reaches $B-c_1$.
This bound is below the truncation threshold, and
\eqref{eq:q-cost} gives
\[
    1-10^{-4}\le
    \int_{f(O)/e}^{f(O)-f(\{a\})}
    \frac{dt}{\max\{t-f(\{a\}),f(O)/e\}}
    \le\log(0.52e)+0.24e<0.999,
\]
where the integral is decreasing in $f(\{a\})$.
It follows that $f(\{a\})<0.24f(O)$.

To prove the second inequality, consider the function
\[
    x\longmapsto
    \int_{f(O)/e}^{f(O)-f(\{a\})}
    \min\left\{\frac1t,\frac{e(1-x)}{f(O)}\right\}\,dt-(1-x).
\]
It is concave since the integrand is the minimum of
two affine functions of $x$.
At $x=f(\{a\})/(f(O)-f(\{a\}))$, its value and derivative
are, respectively,
\[
    2x+\log\frac{f(O)-2f(\{a\})}{f(O)}<-0.006,\qquad
    2-\frac1{1-x}\in
    \left[0,2\left(1-\frac{e f(\{a\})}{f(O)}\right)\right],
\]
where the derivative bound follows from
$\max_{0\le t\le1/3}2t(1-2t)/(1-t)=6-4\sqrt{2}<1/e$.

Now evaluate the function at $x=c_1/(B-c_a)$.
Before the cost reaches $B-c_1$, the first two bounds
in~\eqref{eq:q-first} give the reciprocal of the integrand
divided by $B-c_a$ as a lower bound on $\rho_k$ at the
current gap.
From $B-c_1$ to $B-c_2$, the same lower bound multiplied
by $1-e f(\{a\})/f(O)$ follows from~\eqref{eq:q-second},
since $f(O)-f(S_k)>f(O)/e$.
In particular, $(B-c_a)\rho_k\ge f(O)/e-f(\{a\})>0.12f(O)$,
so the algorithm cannot terminate before reaching $B-c_2$.
Multiplying~\eqref{eq:q-cost} by this factor for the
latter steps and summing, we find that the function
value at $c_1/(B-c_a)$ is at least
\[
    \left(1-\frac{e f(\{a\})}{f(O)}\right)
    \frac{c_1-c_2}{B-c_a}-2\cdot10^{-4}.
\]
A step crossing $B-c_1$ receives weight $1$, which can
only increase the weighted cost.
If $(c_1+c_2)/(2(B-c_a))\le f(\{a\})/(f(O)-f(\{a\}))$,
the tangent bound above gives an upper bound of
\[
    \left(1-\frac{e f(\{a\})}{f(O)}\right)
    \frac{c_1-c_2}{B-c_a}-0.006,
\]
a contradiction.
\end{proof}

We next show that the extensions starting from $\{a\}$
suffice whenever $f(\{a\})\ge10^{-5}f(O)$.
The key observation is that if $c_3<0.15(B-c_a)$,
the cost restriction excludes at most two elements of
$O\setminus\{a\}$, both of which are still considered
for augmentation.

\begin{lemma}\label{lem:q-singleton}
If $\max_{i\in O}f(\{i\})\ge10^{-5}f(O)$, then
$f(S_{\mathrm{out}})\ge(1-1/e)f(O)$.
\end{lemma}

\begin{proof}
Under our assumption that the approximation guarantee
does not hold, Lemmas~\ref{lem:q-modified}
and~\ref{lem:q-ordinary} give
$0.175f(O)<f(\{a\})<0.24f(O)$.
Choose $T$ in the analysis so that
\begin{equation}\label{eq:q-threshold}
    1-\frac{f(O)}{eT}=
    \begin{cases}
    \dfrac{c_1+c_2}{2(B-c_a)},& f(\{a\})\ge0.208f(O),\\[5pt]
    \min\left\{\dfrac{5(c_1+c_2)}{8(B-c_a)}-0.0375,\,0.3125\right\},
       & f(\{a\})<0.208f(O).
    \end{cases}
\end{equation}
In the first case, we use truncated density greedy
throughout.
In the second case, we impose the cost restriction at
the first $S_k$ satisfying $f(O)-f(S_k)\le T$.
Lemma~\ref{lem:q-restriction} ensures that this extension
is considered without knowing $T$.

We give weight $1$ to each step starting before
the cost reaches $B-c_1$ and weight $1/2$ to each
subsequent step until the cost reaches $B-c_2$.
The positive density bounds below ensure that the
extension reaches cost $B-c_2$.
Thus, the weighted cost excluding $a$ is at least
$B-c_a-(c_1+c_2)/2$.

\emph{While the gap exceeds $T$.}
By~\eqref{eq:q-first}, before the cost reaches $B-c_1$,
the maximum density at a gap of $t$ is at least
\begin{equation}\label{eq:q-two}
    \max\left\{\frac{t}{B-c_a},
        \frac{t-2f(\{a\})}{B-c_a-c_1-c_2}\right\}.
\end{equation}
Afterwards, up to cost $B-c_2$, it is at least half
this bound by~\eqref{eq:q-second}.
Indeed, for $t\ge2f(\{a\})$, $t-f(\{a\})\ge t/2$.
For smaller $t$, the claim follows from
\begin{equation}\label{eq:q-half}
    \frac{f(O)/e-f(\{a\})}{B-c_a-c_1-c_2}
    \ge\frac{f(O)/e}{2(B-c_a)-c_1-c_2}
    \ge\frac{f(\{a\})}{B-c_a},
\end{equation}
where we use Lemma~\ref{lem:q-ordinary} and
$2x(1-2x)/(1-x)<1/e$ for $0\le x\le1/3$.
Thus we can apply~\eqref{eq:q-cost} with the above
weights, splitting the step crossing $T$ if necessary.

\emph{Once the gap is at most $T$.}
We show that the remaining weighted cost, multiplied
by $1-10^{-4}$, is at most
$(B-c_a)(1-f(O)/(eT))$.
If $f(\{a\})\ge0.208f(O)$, the density is at least
$T/(B-c_a)$ before cost $B-c_1$ and at least half
this value afterwards, by~\eqref{eq:q-first}
and~\eqref{eq:q-half}.
The claim follows since the remaining decrease in the
gap is at most $T-f(O)/e$.

Suppose now that $f(\{a\})<0.208f(O)$.
Then $c_3<0.15(B-c_a)$ by Lemma~\ref{lem:q-modified}.
Let $\rho_k$ now be the maximum of $\Delta_i(S_k)/c_i$
over the feasible unselected elements satisfying
$c_i\le0.15(B-c_a)$.
At a gap of $t$, the two most expensive elements of
$O\setminus\{a\}$ contribute at most $2(t-f(O)/e)$
before cost $B-c_1$, and at most $f(\{a\})+t-f(O)/e$
afterwards, by~\eqref{eq:q-augment}.
The remaining elements of $O\setminus\{a\}$ have total
cost at most $B-c_a-c_1-c_2$.
Consequently,
\[
    \rho_k\ge
    \frac{1}{1.0001(B-c_a)-c_1-c_2}
    \begin{cases}
        2f(O)/e-t,&c(S_k)<B-c_1,\\
        f(O)/e-f(\{a\}),& B-c_1\le c(S_k)<B-c_2.
    \end{cases}
\]
The extra $10^{-4}(B-c_a)$ in the denominator ensures
that both bounds are below the truncation threshold
after multiplication by $B-c_a$.
Both products exceed $0.12f(O)$.

Consider the following function of the remaining gap,
for $f(O)/e\le t\le T$,
\begin{equation}\label{eq:q-potential}
    \left(1.0751-\frac{c_1+c_2}{B-c_a}\right)
    \log\frac{f(O)/e}{2f(O)/e-t}.
\end{equation}
If $c(S_k)<B-c_1$, adding element $i=x_k$ decreases
\eqref{eq:q-potential} by at least
\[
    \left(1.0751-\frac{c_1+c_2}{B-c_a}\right)
    \log\left(1+\frac{(1-10^{-4})c_i}
    {1.0001(B-c_a)-c_1-c_2}\right)
    \ge(1-10^{-4})\frac{c_i}{B-c_a},
\]
where we use $\log(1+x)\ge2x/(2+x)$ for $x\ge0$
and $c_i\le0.15(B-c_a)$.
After cost $B-c_1$, the derivative of the logarithm
in~\eqref{eq:q-potential} is at least $e/f(O)$.
Thus the decrease is at least
$(1-10^{-4})c_i/(2(B-c_a))$, since
\[
    \left(1-\frac{e f(\{a\})}{f(O)}\right)
    \left(1+\frac{0.075(B-c_a)}{1.0001(B-c_a)-c_1-c_2}\right)
    \ge\frac12.
\]
Indeed, substituting the lower bound on $c_1+c_2$
from Lemma~\ref{lem:q-ordinary} and clearing denominators
reduces the last inequality to
$(1-2ex)(1-3x+10^{-4}(1-x))+0.15(1-ex)(1-x)\ge0$
at $x=f(\{a\})/f(O)$.
The left-hand side decreases on $[0.175,0.208]$
and is positive at $0.208$.

At $t=T$, the value of~\eqref{eq:q-potential}
is at most $1-f(O)/(eT)$.
To see this, divide $1-f(O)/(eT)$ by the logarithm
in~\eqref{eq:q-potential} at $T$.
The resulting quotient equals
\[
    \int_0^1
    \left(\frac{f(O)}{eT}\right)^x
    \left(\frac{2f(O)}{eT}-1\right)^{1-x}\,dx.
\]
By concavity of the weighted geometric mean, this integral
is concave in $f(O)/(eT)$.
For $(c_1+c_2)/(2(B-c_a))$ between $0.21$ and $0.28$,
the latter quantity is affine in $(c_1+c_2)/(2(B-c_a))$
by~\eqref{eq:q-threshold}.
At both endpoints the integral exceeds
$1.0751-(c_1+c_2)/(B-c_a)$ by more than $0.0004$.
Beyond $0.28$ the integral is constant and the coefficient
decreases. This proves the bound since
$(c_1+c_2)/(2(B-c_a))>0.21$ by Lemma~\ref{lem:q-ordinary}.

It remains to account for the step crossing $T$.
If the gap at the end of this step is $t\le T$,
the part of its weighted cost corresponding to the
decrease from $T$ to $t$, multiplied by $1-10^{-4}$,
is at most $(B-c_a)(T-t)/T$ by~\eqref{eq:q-two}.
Adding $(T-t)/T$ to~\eqref{eq:q-potential} gives a
convex function of $t$.
Its values at both $f(O)/e$ and $T$ are at most
$1-f(O)/(eT)$.
Summing the subsequent decreases in~\eqref{eq:q-potential}
proves the claimed bound.

Combining the two cost bounds and using~\eqref{eq:q-cost}
gives
\begin{equation}\label{eq:q-final-integral}
    \int_T^{f(O)-f(\{a\})}
    \frac{dt}{\max\left\{t,\dfrac{(B-c_a)(t-2f(\{a\}))}
                                      {B-c_a-c_1-c_2}\right\}}
    -\frac{f(O)}{eT}+\frac{c_1+c_2}{2(B-c_a)}
    \ge-2\cdot10^{-4}.
\end{equation}
If the gap stays above $T$ up to cost $B-c_2$,
the first cost bound alone suffices.

We finish by showing that the left-hand side is too small.
By Lemma~\ref{lem:q-ordinary}, the two terms in the
denominator are equal at
$2(B-c_a)f(\{a\})/(c_1+c_2)<f(O)-f(\{a\})$.
Whenever this point is at least $T$, splitting the
integral there gives
\begin{align}
   &\left(1-2\log\frac32\right)\frac{c_1+c_2}{2(B-c_a)}
      +1-\frac{f(O)}{eT}+\log\frac{f(O)}{eT}\notag\\
   &\quad+\frac{c_1+c_2}{B-c_a}
       \log\frac{3f(\{a\})(B-c_a)}{f(O)(c_1+c_2)}
       +\frac{B-c_a-c_1-c_2}{B-c_a}
       \log\frac{(f(O)-3f(\{a\}))(B-c_a)}{f(O)(B-c_a-c_1-c_2)}.
       \label{eq:q-evaluation}
\end{align}
By Jensen's inequality, the last two terms sum to at most zero.
We view~\eqref{eq:q-evaluation} as a function of
$f(\{a\})/f(O)$ and $(c_1+c_2)/(2(B-c_a))$.
Since $(x,t)\mapsto t\log(x/t)$ is concave, the expression
is jointly concave on each region where $f(O)/(eT)$ is
affine in the second argument.

Suppose first that $f(\{a\})\ge0.208f(O)$.
We can use the bound $T/(B-c_a)$ with the same weights
throughout the extension.
Thus, by~\eqref{eq:q-cost}, we have the stronger inequality
\[
    \int_{f(O)/e}^{f(O)-f(\{a\})}
    \frac{dt}{\max\left\{t,T,
       \dfrac{(B-c_a)(t-2f(\{a\}))}{B-c_a-c_1-c_2}\right\}}
    -1+\frac{c_1+c_2}{2(B-c_a)}\ge-2\cdot10^{-4}.
\]
The left-hand side is concave in the second argument
since the integrand is the minimum of affine functions,
omitting the last term when $t\le2f(\{a\})$.
For $(c_1+c_2)/(2(B-c_a))\le0.35$, the splitting point
is at least $T$ since $0.208/0.35>1/(0.65e)$.
Hence the left-hand side equals~\eqref{eq:q-evaluation}.
At $(0.208,0.298)$ the value is less than $-0.00113$,
the first partial derivative is negative and the second
has absolute value less than $0.00004$.
The tangent plane thus gives an upper bound of $-0.001$.
At $0.35$ the derivative in the second argument is
\[
    2-\frac1{0.65}
    -2\log\frac{0.35(f(O)-3f(\{a\}))}{0.30f(\{a\})}<0.
\]
By concavity the bound holds for larger costs as well.

Suppose now that $0.175f(O)<f(\{a\})<0.208f(O)$.
For $(c_1+c_2)/(2(B-c_a))\le0.325$, the splitting point
is again at least $T$, since $0.175/0.325>1/(0.6875e)$.
When the second argument lies in $[0.21,0.28]$, we use
the tangent plane to~\eqref{eq:q-evaluation} at
$(0.175,0.2455)$.
Here the value is less than $-0.00037$, the first
partial derivative is negative and the second has
absolute value less than $0.001$.
Thus the expression is less than $-0.0003$.
On $[0.28,0.325]$, dropping the last two terms
of~\eqref{eq:q-evaluation} gives the upper bound
\[
    (1-2\log(3/2))\cdot0.325+0.3125+\log(0.6875)<-0.0007.
\]
Beyond $0.325$, $T$ is constant and the left-hand side
of~\eqref{eq:q-final-integral} is concave in the second
argument by the same reasoning as above.
Its derivative at $0.325$ is
\[
    1-2\log\frac{0.325(f(O)-3f(\{a\}))}{0.35f(\{a\})}<0.
\]
This contradicts~\eqref{eq:q-final-integral} and proves
the lemma.
\end{proof}

\subsection{Greedy extensions starting from the empty set}

Let $a$ again be an element of maximum singleton value
in $O$. It remains to consider the case $f(\{a\})<10^{-5}f(O)$.
We first show that if \emph{Greedy+Singleton} does not
attain the desired approximation ratio, then every
element of $O$ has small cost.

\begin{lemma}\label{lem:q-small}
If $f(\{a\})<10^{-5}f(O)$ and $A<(1-1/e)f(O)$,
then $c_i\le10^{-4}B$ for all $i\in O$ and $c(O)>3B/4$.
\end{lemma}

\begin{proof}
Let $z$ be an element of maximum cost in $O$.
Suppose that $c_z>10^{-4}B$.
For each set $S_k$ generated by
Algorithm~\ref{alg:greedy-singleton}, let $\rho_k$ denote
the maximum marginal density $\Delta_i(S_k)/c_i$ among
all feasible unselected elements, or zero if none exists.
Whenever $c(S_k)<(1-4\cdot10^{-5})B$, each infeasible
element $i\in O\setminus S_k$ has cost greater than
$4\cdot10^{-5}B$ and hence marginal density less than
$f(O)/(4B)$.
Separating $z$ and using submodularity, we obtain
\[
    f(O)-f(S_k)\le f(\{a\})+
    (B-c_z)\max\left\{\rho_k,\frac{f(O)}{4B}\right\}.
\]
Since $f(O)-f(S_k)>f(O)/e$, we have
\[
    \rho_k\ge
    \frac{(1-e\cdot10^{-5})(f(O)-f(S_k))}{B-c_z}>0.
\]
Thus the algorithm reaches a set of cost at least
$(1-4\cdot10^{-5})B$.
Since each step decreases the gap by $c_{x_k}\rho_k$,
repeatedly applying $1-x\le e^{-x}$ gives, at the first
such set,
\[
    f(O)-f(S_k)\le f(O)
    \exp\left(-\frac{(1-e\cdot10^{-5})(1-4\cdot10^{-5})B}
                     {B-c_z}\right)<\frac{f(O)}e,
\]
a contradiction.
Hence $c_z\le10^{-4}B$.

If $c(O)\le3B/4$, all unselected elements of $O$ are
feasible whenever $c(S_k)<B-c_z$.
Thus $\rho_k\ge4(f(O)-f(S_k))/(3B)$.
The same argument bounds the gap at the first set of
cost at least $B-c_z$ by $f(O)e^{-4(B-c_z)/(3B)}<f(O)/e$,
again a contradiction.
\end{proof}

By Lemma~\ref{lem:q-small}, we may discard all elements
of cost greater than $10^{-4}B$ for the extensions from
$\emptyset$.
At each scale $s$ in Algorithm~\ref{alg:quadratic},
we apply modified density greedy with $\delta=10^{-3}As/B$.
In the second rule of~\eqref{eq:q-scores}, we replace
$\Delta_i(S)$ by
\begin{equation}\label{eq:q-bonus}
    \begin{cases}
    \Delta_i(S)+100A(s/B)^2,
      &\text{if }c_i\ge s\text{ and }
       |\{j\in S:c_j\ge s\}|<\lceil10^{-4}B/s\rceil,\\
    \Delta_i(S),&\text{otherwise}.
    \end{cases}
\end{equation}
We evaluate the resulting solutions using $f$.
Elements discarded after an extension are excluded
from all subsequent extensions, including those at
the same scale.

\begin{lemma}\label{lem:q-empty}
If $\max_{i\in O}f(\{i\})<10^{-5}f(O)$, then
$f(S_{\mathrm{out}})\ge(1-1/e)f(O)$.
\end{lemma}

\begin{proof}
Suppose otherwise.
Index the elements of $O$ in nonincreasing order of cost
and let $j$ be the smallest index with
$\sum_{i=1}^j c_i\ge B/2$.
By Lemma~\ref{lem:q-small}, $c_j>B/(4n)$.
Indeed, elements of cost at most $B/(4n)$ have total
cost at most $B/4$.
By the choice of $j$, Lemma~\ref{lem:q-small} and the
Cauchy--Schwarz inequality, we have
\begin{equation}\label{eq:q-moments}
    \frac{c_j}{2B}\le\sum_{i\in O}\frac{c_i^2}{B^2}\le10^{-4},
    \qquad j\sum_{i\in O}\frac{c_i^2}{B^2}\ge\frac14.
\end{equation}

Consider the extensions from $\emptyset$ up to and
including the first scale at most $c_j$.
Choose the first extension that discards an element of $O$.
If there is no such extension, choose the last extension
at that scale.
Let $s$ be the scale of the chosen extension.
Then $c_j\le1.01s$, and all elements of $O$ are available
at its beginning.
We analyze this extension until the cost reaches $B-c_j$.

At $S_k$, let $\rho_k$ denote the maximum of the gain
in~\eqref{eq:q-bonus} divided by $B(1-e^{-c_i/B})$
over all feasible unselected elements still available.
We set $\rho_k=0$ if no such element exists.
Since $1-e^{-x}\le x-0.49x^2$ for $0\le x\le10^{-4}$,
\begin{equation}\label{eq:q-sum}
    \sum_{i\in O}(1-e^{-c_i/B})
    \le 1-0.49\sum_{i\in O}\frac{c_i^2}{B^2}.
\end{equation}
As long as all unselected elements of $O$ are feasible,
submodularity therefore gives
\[
    B\rho_k\ge
    \left(1+0.49\sum_{i\in O}\frac{c_i^2}{B^2}\right)
    (f(O)-f(S_k)).
\]
We can increase the coefficient of $f(O)-f(S_k)$
in one of the following two ways.

\emph{Case 1.} An element of $O$ of cost at least $s$
belongs to some $S_k$ with $c(S_k)\le B/10$.
From then on, the sum in~\eqref{eq:q-sum} over
$O\setminus S_k$ decreases from its initial value
by at least $1-e^{-s/B}\ge0.99s/B$.
Thus we can increase the coefficient by $0.99s/B$.

\emph{Case 2.} No such element is selected.
Then the chosen extension discards no element and $s\le c_j$.
Whenever $c(S_k)<B/10$, the first $j$ elements of $O$
are unselected and each has an additional gain of
$100A(s/B)^2$.
Indeed, selecting $\lceil10^{-4}B/s\rceil$ elements
of cost at least $s$ by then would trigger a deletion.
Since $A\ge f(O)/3$, we can increase the coefficient
by $30j(s/B)^2$ at these steps.

In either case the coefficient lies in $[1,1.004]$,
since $js\le B$ in Case~2.
Consider a step at which this coefficient is $t$.
While all unselected elements of $O$ are feasible,
$B\rho_k\ge t(f(O)-f(S_k))$ holds even after truncation
at $30000A$.
Ignoring rounding and the additional gain of the
selected element for the moment, the gap after the step
is at most
\[
    \bigl(1-t(1-e^{-c_{x_k}/B})\bigr)(f(O)-f(S_k))
    \le e^{-tc_{x_k}/B}(f(O)-f(S_k)),
\]
where the inequality follows from concavity of $1-e^{-x}$.
Rounding costs at most $\delta c_{x_k}/B$ at this step.
By~\eqref{eq:q-bonus}, the total error from rounding
and the additional gains over the entire extension
is at most
\begin{equation}\label{eq:q-round}
    \delta+100A(s/B)^2\lceil10^{-4}B/s\rceil
    \le0.021\frac{s}{B}f(O).
\end{equation}

\emph{Loss from infeasible elements.}
Let $S_v$ be the first set of cost at least $(1-10^{-4})B$.
Such a set exists, since otherwise all unselected
elements of $O$ remain feasible at termination.
Let $S_u$ be the last set with $c(S_u)\le0.98B$.
Since every selection costs at most $10^{-4}B$,
we have $0.02B\le B-c(S_u)\le0.0201B$.
Fix $z\in O\setminus S_v$.
Between $S_u$ and $S_v$, element $z$ remains feasible
at the beginning of every step, and its marginal gain
is at least $\Delta_z(S_v)$ by diminishing returns.
Using the exponential bound up to $S_u$ and comparing
each subsequent selection with $z$ up to $S_v$ gives
\begin{align*}
    &0.99995\left(1-\frac{c(S_u)}B-10^{-4}\right)
    \min\left\{30000A,\frac{\Delta_z(S_v)}{1-e^{-c_z/B}}\right\}\\
    &\quad\le f(O)e^{-c(S_u)/B}-(f(O)-f(S_v))
              +0.021\frac{s}{B}f(O)\\
    &\quad<1.02\frac{f(O)}e\cdot0.99995
               \left(1-\frac{c(S_u)}B-10^{-4}\right).
\end{align*}
Here we used~\eqref{eq:q-round} once for all steps,
$1-e^{-x}\ge0.99995x$ for $0\le x\le10^{-4}$ and
$e^x-1\le1.011x$ for $0\le x\le0.0201$.
Since $30000A>1.02f(O)/e$, we obtain
\[
    \Delta_z(S_v)\le1.02\frac{f(O)}e(1-e^{-c_z/B}).
\]

Now consider any step with $c(S_k)<B-c_j$.
Each infeasible element of $O\setminus S_k$ costs
more than $c_j$, so their total cost is at most $B/2$.
If any such element exists, then $c(S_k)>(1-10^{-4})B$, so $k\ge v$.
By the preceding bound and diminishing returns, each
such element contributes at most
$1.02(f(O)/e)(1-e^{-c_i/B})$ to the gap.
Thus $B\rho_k\ge0.98f(O)/e$, since otherwise
\[
    f(O)-f(S_k)\le
    \frac{f(O)}e\left(0.98\frac{c(O)}B+
    0.04\sum_{\substack{i\in O\setminus S_k\\c(S_k)+c_i>B}}
          \frac{c_i}B\right)\le\frac{f(O)}e.
\]
In particular, the extension reaches cost $B-c_j$.

For each infeasible $i\in O\setminus S_k$, the excess of
$\Delta_i(S_k)$ over $B\rho_k(1-e^{-c_i/B})$ is at most
$0.04(f(O)/e)c_i/B$.
Subtracting these excesses from the gap before
applying~\eqref{eq:q-sum}, we obtain
\[
    B\rho_k\ge t\left(f(O)-f(S_k)-
    0.04\frac{f(O)}e
    \sum_{\substack{i\in O\setminus S_k\\c(S_k)+c_i>B}}
          \frac{c_i}B\right)
\]
with the same coefficient $t$ as above.
As in Section~\ref{sec:cubic}, the total cost incurred after
element $i$ becomes infeasible is at most $c_i$.
Since $t\le1.004$ and $1-e^{-c_{x_k}/B}\le c_{x_k}/B$,
interchanging the order of summation bounds the total
loss by
\[
    0.041\frac{f(O)}e
    \sum_{i\in O}\frac{c_i}{B}
    \sum_{\substack{k:\,c(S_k)<B-c_j\\ c(S_k)+c_i>B}}\frac{c_{x_k}}B
    \le0.041\frac{f(O)}e\sum_{i\in O}\frac{c_i^2}{B^2}.
\]

\emph{Combining the bounds.}
Consider the first set $S_k$ with $c(S_k)\ge B-c_j$.
In Case~1 the increase in the coefficient applies
to a total cost of at least $B-c_j-B/10$, and in
Case~2 to a total cost of at least $B/10$.
Thus the sum of $tc_{x_i}/B$, with $t$ taken at each
step $i<k$, is at least
\begin{align*}
    &1+0.489\sum_{i\in O}\frac{c_i^2}{B^2}-\frac{c_j}B+
    \begin{cases}
       0.890s/B,&\text{in Case~1},\\
       3j(s/B)^2,&\text{in Case~2}
    \end{cases}\\
    &\qquad\ge1+0.08\left(\sum_{i\in O}\frac{c_i^2}{B^2}
                       +\frac{s}{B}\right).
\end{align*}
In Case~1 the last inequality follows from
\eqref{eq:q-moments} and $c_j\le1.01s$.
In Case~2, by~\eqref{eq:q-moments},
\[
    0.409\sum_{i\in O}\frac{c_i^2}{B^2}+3j(s/B)^2
    \ge 2\frac{s}B\sqrt{3\cdot0.409/4}>1.10\frac{s}B.
\]
Multiplying the exponential factors and adding the error
bounds gives
\begin{align*}
    f(O)-f(S_k)
    &\le\frac{f(O)}e
       \exp\left(-0.08\left(\sum_{i\in O}\frac{c_i^2}{B^2}
                           +\frac{s}{B}\right)\right)\\
    &\quad+0.041\frac{f(O)}e\sum_{i\in O}\frac{c_i^2}{B^2}
           +0.021\frac{s}{B}f(O)<\frac{f(O)}e,
\end{align*}
where we used $1-e^{-x}\ge0.99x$ for $0\le x\le0.004$.
This is a contradiction.
\end{proof}

\subsection{Approximation guarantee and query count}
\begin{theorem}\label{thm:quadratic}
For problem~\eqref{eq:intro-problem},
Algorithm~\ref{alg:quadratic} deterministically returns
a feasible solution $S_{\mathrm{out}}$ satisfying
\[
    f(S_{\mathrm{out}})\ge(1-1/e)f(O)
\]
using $O(n^2)$ value queries.
\end{theorem}

\begin{proof}
The approximation guarantee follows from
Lemmas~\ref{lem:q-singleton} and~\ref{lem:q-empty}.
Algorithm~\ref{alg:greedy-singleton} uses $O(n^2)$ value queries.
The gain in~\eqref{eq:q-bonus} is nonincreasing as
the selected set grows and can be computed with one
value query given the current solution value.
As in the proof of Theorem~\ref{thm:greedy}, the bucket
implementation of either rule in~\eqref{eq:q-scores}
uses $O(n(K+1))$ value queries, where
$K=\lfloor30000A/\delta\rfloor$.
We assume exact score comparisons and process each
bucket in the fixed ordering of $V$.

For each enumerated singleton $\{a\}$, we have
$\delta=10^{-5}f(\{a\})\ge10^{-10}A$.
Hence $K=O(1)$, and by Lemma~\ref{lem:q-restriction}
there are at most eight extensions for each singleton.
To implement the augmentation, fix an element $i$ and
consider the last set $S_k$ in the sequence with
$i\notin S_k$ and $c(S_k)+c_i\le B$, if such a set exists.
By monotonicity, $f(S_j\cup\{i\})\le f(S_k\cup\{i\})$
for all $j\le k$.
Thus, it suffices to query $f(S_k\cup\{i\})$ once for
each $i$, requiring at most $n$ additional value queries
per extension.
Summing over all singletons gives $O(n^2)$ value queries.

Finally, each extension starting from $\emptyset$ at
scale $s$ requires $O(nB/s)$ value queries.
If the algorithm discards elements after an extension,
we charge its queries equally to these elements.
At least $10^{-4}B/s$ elements are discarded, so each
is charged $O(n)$ value queries at most once.
There is only one extension that discards no element at each
scale.
Since $n>10^5$, the smallest scale exceeds $B/(4.04n)$.
The scales decrease geometrically, so these extensions
require $O(n\sum_s B/s)=O(n^2)$ value queries in total.
This proves the theorem.
\end{proof}

\section{A Superlinear Lower Bound for Deterministic Algorithms}\label{sec:dql-lower}

Could a deterministic algorithm attain the same approximation ratio
using a nearly linear number of queries? We rule this out even under a
cardinality constraint.

\begin{theorem}\label{thm:dql-lower}
For unit costs and budget $k=\lfloor n^{2/3}\rfloor$, every deterministic
algorithm that guarantees a $(1-1/e)$-approximation for normalized
monotone submodular functions requires $\Omega(n^{4/3})$ value queries
in the worst case. This holds even if the algorithm can query
infeasible sets.
\end{theorem}

We construct the answers before choosing the optimal set.
A \emph{transcript} records the queries and the answers in order.
We will ensure that every feasible set in the transcript has value
strictly below $(1-1/e)M_0$, where $M_0=1-k^{-3}$. We then realize
the transcript by a single function whose optimum is $M_0$.
Recording the output as an additional query also handles algorithms
that return a set they have never queried.

\subsection{Answering queries in batches}
Let $V=[n]$, let all costs be one and set
\begin{equation*}
 k=\lfloor n^{2/3}\rfloor,\quad q=\lfloor q_0 n^{4/3}\rfloor,\quad
 L=\lfloor\lambda n\rfloor,\quad K=\lceil10k\log n\rceil,\quad
 M_0=1-k^{-3}.
\end{equation*}
Here $q$ is the query limit, $L$ is the batch size and $K$ is the
cutoff above which every query receives the answer $M_0$.
We fix $t=1000$, $c_0=10^6 t$ and $\nu=10^{-8}$.
First choose a sufficiently small constant $\eta>0$, then a sufficiently
large constant $B_0$, then $\lambda>0$ sufficiently small with
$\lambda/\eta\le10^{-7}$, and finally $q_0>0$ sufficiently small with
$q_0/\nu\le10^{-19}$. Put
$b=B_0\sqrt k$, $\beta=10^6 b$ and $J=40\beta$.
We take $q_0$ small enough that $(1+q/L)J\le k/10$ for large $n$.

The exponent $4/3$ comes from the two scales in this choice.
A batch contains $\Theta(n)$ queries and shifts the interpolation by
$J=\Theta(\sqrt{k})$. Thus $\Theta(\sqrt{k})$ batches can be processed
before the total shift becomes a constant fraction of $k$, giving
$\Theta(n\sqrt{k})=\Theta(n^{4/3})$ queries.

Identify sets with their incidence vectors and write
$x(D)=\sum_{i\in D}x_i$. For any set function $h$ let
$\Delta_i h(S)=h(S\cup\{i\})-h(S)$ for $i\notin S$.
Differences in distinct coordinates commute. The notation $A$ in
this section refers to an interpolation function.

Group the first occurrences of nonempty queries of size at most $K$
into consecutive batches of size $L$, allowing a shorter last batch.
Let $p$ be the number of nonempty batches. We then have $p\le 1+q/L$.
For a completed batch $\dqlQ_j$ use the function
$a_j:[0,1]^V\to\mathbb R$ constructed in Appendix~\ref{app:interpolation}.
Its two defining properties for the online evaluation are
\[
 a_j(x)\le x(V)\quad(x\in[0,1]^V),\qquad a_j(Q)=|Q|\quad(Q\in\dqlQ_j).
\]
The first inequality bounds the contribution of each batch. The
equality lets us answer a query before its batch is complete.

Let $\sigma(u)$ be zero on $u\le-18$, one on $u\ge-12$, and
$3v^2-2v^3$ with $v=(u+18)/6$ in between. In particular,
$0\le\sigma'\le1/4$ and $\sigma'$ is Lipschitz.
Define $A_0=0$ and, successively for $1\le j\le p$,
\begin{align}
 u_j(x)&=(x(V)-jJ-A_{j-1}(x))/\beta,\notag\\
 A_j(x)&=\beta\log\!\left(e^{A_{j-1}(x)/\beta}
       +\sigma(u_j(x))e^{(a_j(x)-jJ)/\beta}\right),\qquad A=A_p .
 \label{eq:dql-online}
\end{align}
The sequence $A_j(x)$ is nondecreasing in $j$, so $u_j(x)$
decreases by at least $40$ at each step. For a query $Q$ in batch
$j$, evaluate $A_j(Q)$ using only the completed batches and
$a_j(Q)=|Q|$. If $\sigma(u_j(Q))=1$, then $A_j(Q)\ge |Q|-jJ$.
Otherwise $A_{j-1}(Q)>|Q|-jJ$. All subsequent multipliers are
therefore zero. Thus
\begin{equation}
 A(Q)=A_j(Q)\ge|Q|-jJ\quad (Q\in\dqlQ_j),\qquad
 A(\varnothing)=0,\qquad 0\le A(x)\le x(V)+\beta\log(p+1).
 \label{eq:dql-exact}
\end{equation}
This proves exact consistency with the online evaluation, including
when the last batch is incomplete.

Let $P$ be a fixed smooth nondecreasing function on the real line
with $0\le P'\le1$, equal to zero on $(-\infty,2]$ and of derivative
one on $[3,\infty)$. Put $H_0=n^{0.36}$ and
\[
 D(s)=H_0 k P(s/k),\qquad l(T)=D'(|T|).
\]
The term $D$ vanishes on feasible sets. Its extra slope on large
sets lets us handle queries above size $5k$ without the local
construction used for smaller sets. Using the online value of $A$ just described, form
\begin{equation}
 g(S)=\exp\left(-\frac{|S|}k
   -\frac{c_0(|S|-2A(S))+D(|S|)}{k^2}\right),\qquad H(S)=1-g(S).
 \label{eq:dql-g}
\end{equation}
Return $\min\{M_0,H(S)\}$ on nonempty queries of size at most $K$,
zero at the empty set, and $M_0$ above $K$. Cache the answers.
If an algorithm stops early, process its output as one more query.
All subsequent arguments also apply to a prefix without an output.

For any recorded nonempty feasible set $S$ in batch $j$,
$D(|S|)=0$ and \eqref{eq:dql-exact} gives $A(S)\ge |S|-jJ$.
As $pJ\le k/10$ and $k>c_0$ for large $n$,
\[
 -\log g(S)\le(1-c_0/k)|S|/k+2c_0pJ/k^2\le 1-c_0/(2k).
\]
The answer is therefore at most
\begin{equation}\label{eq:output-gap}
 1-e^{-1+c_0/(2k)}\le 1-e^{-1}-\frac{c_0}{2ek}
 <(1-1/e)M_0 .
\end{equation}
The empty set satisfies the same strict upper bound.

\subsection{Extending the transcript}
To understand the extension, fix a prospective optimal $k$-set $O$
and write $S=T\cup U$ with $T=S\setminus O$, $U=S\cap O$, and
$r=|U|$. Call the coordinates in $O$ hidden and those outside it
ordinary. The function $1-g(T)(1-r/k)$ already has value one at $O$.
It also agrees with $H$ whenever $r=0$. Our task is to correct its
values on recorded sets that intersect $O$ without destroying
submodularity elsewhere. Write
\begin{equation}
 F(T\cup U)=1-g(T)(1-r/k)+\frac{g(T)}{k^2}W(T,U).
 \label{eq:dql-F}
\end{equation}
At a recorded set of size at most $K$, the requirement $F(S)=H(S)$
is equivalent to
\begin{equation}\label{eq:dql-match}
 W(T,U)=X(T,U),\qquad
 X(T,U)=k^2\left(1-\frac{g(T\cup U)}{g(T)}-\frac rk\right).
\end{equation}
Imposing this identity everywhere would give back $H$ and remove
the advantage of the hidden set. We impose it only at recorded sets.

\begin{lemma}[Extension of the transcript]\label{lem:extension}
For any transcript of at most $q$ queries answered as above,
there exist a $k$-set $O$ and a correction $W$ satisfying
\eqref{eq:dql-match} on all recorded sets of size at most $K$.
The function $F$ in \eqref{eq:dql-F} is normalized, monotone and
submodular on $2^V$, with $F(O)=1$ and $F(S)\ge M_0$ for $|S|>K$.
\end{lemma}

We describe the construction behind the lemma.
For each batch, a weighted Euclidean projection gives an exact fit
to the query sizes. A second interpolation averages over random
restrictions of the coordinates. This controls the derivatives of
the weights used to combine batches. Appendix~\ref{app:interpolation}
proves that the two interpolations can be combined while retaining
the exact values needed for online answers.

We next choose $O$ using the geometry of the recorded sets.
Appendix~\ref{app:selection} groups queries by Hamming distance.
If a neighborhood contains few queries, projecting the indicator
of $O$ onto their span, after centering, gives a vector $z$ of
small norm such that $z(Q)=|Q\cap O|$ at all these queries.
If a neighborhood contains many queries, we exclude a representative
set from $O$. A nearby query can then meet $O$ only through its
difference from the representative. Four successive radii suffice
to reduce the number of hidden elements in the remaining queries
to a constant.

The local linear fits supply the freedom to modify $W$ away from
the transcript. For example, a multiple of $r-z(T\cup U)$ vanishes
at every query in the neighborhood. Adding such terms allows the
hidden marginal gains to be controlled before truncation.
Appendix~\ref{app:extension} constructs the local corrections and
combines them with weights that depend only on $T$.
This preserves submodularity in the hidden coordinates. For ordinary
coordinates the delicate case is $r$ close to $k$, since the
factor $1-r/k$ in \eqref{eq:dql-F} then gives little room for error.
The construction makes $W$ proportional to $k-r$ in this range.
Appendix~\ref{app:verification} verifies all the difference inequalities
and completes the proof of Lemma~\ref{lem:extension}.

\subsection{Completing the lower bound}
\begin{proof}[Proof of Theorem~\ref{thm:dql-lower}]
Run a deterministic algorithm against the specified answers.
If it stops before making $q$ queries, record its output as one
additional query. Otherwise keep the first $q$ queries.
Apply Lemma~\ref{lem:extension} to this transcript, treating the
last batch as complete even if it is short, and set
\[
 f(S)=\min\{M_0,F(S)\}.
\]
Truncation at a constant preserves monotonicity and submodularity.
The function $f$ is normalized, agrees with every recorded answer
and has optimum $M_0$ because $|O|=k$ and $F(O)=1$.

On this fixed function the algorithm reproduces the transcript
by determinism. If it stopped early, its feasible output violates
the guarantee by \eqref{eq:output-gap}. Otherwise this instance
forces at least $q$ queries. Since $q=\lfloor q_0 n^{4/3}\rfloor$
for an absolute constant $q_0>0$, the result follows.
\end{proof}

The gap in \eqref{eq:output-gap} also gives the same lower bound
for the slightly weaker guarantee $1-1/e-n^{-2/3}$, since $c_0/(2e)>1$
and $k\le n^{2/3}$.

\section{Conclusion}\label{sec:conclusion}
We gave two deterministic greedy algorithms for budgeted submodular
maximization at the optimal approximation ratio of $1-1/e$.
The first matches the precision of each greedy extension to the
scale of its starting set and uses $O(n^3)$ value queries.
The second avoids pair enumeration and reduces the bound to $O(n^2)$.
Our lower bound shows that even with unit costs, every deterministic
algorithm attaining this ratio needs $\Omega(n^{4/3})$ queries in the
worst case. Determining the tight query complexity remains open.
In particular, it would be useful to know whether arbitrary costs
make the problem strictly harder than the cardinality case in this model.

\section*{Acknowledgments}

This work was supported in part by the National Natural Science
Foundation of China (Grant Nos.~12501450, 12571382, T2341006, and
12401425) and the China Postdoctoral Science Foundation
(Grant No.~2026T190829).
The authors conducted this research with assistance
from OpenAI's GPT-6.2 Astra and take full responsibility
for the results presented in this paper.

\clearpage
\appendix
\renewcommand{\thesection}{\Alph{section}}
\renewcommand{\thesubsection}{\thesection.\arabic{subsection}}
\renewcommand{\theHequation}{app.\Alph{section}.\arabic{equation}}
\makeatletter
\renewcommand{\@seccntformat}[1]{%
  \ifcsname prefix@#1\endcsname\csname prefix@#1\endcsname\fi
  \csname the#1\endcsname.\hskip 0.5em}
\def\prefix@section{Appendix~}
\makeatother
\section{Interpolation of the oracle answers}\label{app:interpolation}

We prove Lemma~\ref{lem:extension} in four steps. This appendix
constructs the batch functions in \eqref{eq:dql-online} and derives
the difference estimates for $g$ in \eqref{eq:dql-g}.
Appendix~\ref{app:selection} chooses $O$. Appendix~\ref{app:extension}
constructs $W$, and Appendix~\ref{app:verification} verifies that
the resulting $F$ has all the properties of the lemma.

To specify precisely how small errors are used, we write $o_*(1)$ for
quantities bounded in absolute value by
$C(\eta+B_0^{-1})+o_n(1)$, where $C$ may depend on the fixed numerical
constants, including $t,c_0,\nu$, but is independent of the four tunable
constants. Ordinary $o(1)$ refers to $n\to\infty$ with all constants
fixed. All bounds are uniform in the transcript and the arguments of the
functions. Write $\dqltO$ for auxiliary bounds suppressing powers of
$\log n$. All logarithms are natural.

\subsection{An interpolation for one batch}
We use two functions for a batch $\dqlQ_j$. The first interpolates
the query sizes exactly, with coordinatewise second derivative bounds
of order $\eta$. The second has second derivative bounds of order $1/b$.
We combine them to give an exact interpolant within $21b$ of the second
function. This uniform bound permits batches of linear size with a
shift of only $O(\sqrt k)$ per batch.

\paragraph{The exact interpolation}
Fix a nonempty batch $\dqlQ_j$ and write
$\dqlQ_j^+=\dqlQ_j\cup\{\varnothing\}$. The additional zero vector
does not affect the span. Let $U$ be a matrix whose columns
are a basis of the span of its incidence vectors in $\mathbb R^V$.
For $d\in[\eta,1]^V$, write $D=\operatorname{diag}(d)$ and let $P$
be the orthogonal projection onto the column space of $D^{1/2}U$.
There exists a choice of $d$ for which
\begin{equation*}
 d_i P_{ii}\le\eta\quad(i\in V),\qquad
 E_j=\{i:d_i<1\},\qquad |E_j|\le L/\eta .
\end{equation*}
To see this, minimize
\[
   \log\det(U^\top D U)+\eta\sum_{i\in V}d_i^{-1}
\]
over $[\eta,1]^V$. The matrix $U^\top D U$ is positive definite,
so a minimum exists. Since
$P=D^{1/2}U(U^\top D U)^{-1}U^\top D^{1/2}$,
the partial derivative with respect to $d_i$ is
$(d_iP_{ii}-\eta)/d_i^2$. At $d_i=1$ this derivative is nonpositive
at a minimum. In the interior it is zero. At $d_i=\eta$ it must be
nonnegative, and $P_{ii}\le1$ forces equality. Hence
$d_iP_{ii}\le\eta$, with equality if $d_i<1$.
The bound on $|E_j|$ follows from $\operatorname{tr}P\le L$.
Fix one such choice permanently on completing each batch.

Write $e_i=1-d_i$ and let $\mathcal Z_j$ be
the convex hull of the incidence vectors in $\dqlQ_j^+$. In this
subsection $d,D,e$ depend on the batch. For $x\in[0,1]^V$, put
\[
 a_j^0(x)=\langle e,x\rangle+
 \max_{z\in\mathcal Z_j}\sum_{i\in V}d_i(2x_i z_i-z_i^2),
 \qquad z_j(x)=\text{the maximizing vector}.
\]
The maximizer is unique, and $D^{1/2}z_j(x)$ is the Euclidean
projection of $D^{1/2}x$ onto $D^{1/2}\mathcal Z_j$. We may project
the input first by $P$. Projection onto a closed convex set is nonexpansive.
Indeed, if $u,v$ project to $u',v'$, adding the two projection
inequalities gives $\|u'-v'\|_2^2\le\langle u'-v',u-v\rangle$.
Since the difference of the projected points is in the range of $P$,
we obtain
\begin{align}
 \|D^{1/2}(z_j(x)-z_j(y))\|_2
 &\le \|PD^{1/2}(x-y)\|_2\le\|x-y\|_2,\notag\\
 d_i|z_{j,i}(x)-z_{j,i}(y)|
 &\le \sqrt{d_iP_{ii}}\,\|PD^{1/2}(x-y)\|_2
 \le \eta\|x-y\|_1 .
 \label{eq:dql-mean}
\end{align}
The last inequality uses $\|PD^{1/2}\dqlI_{\{l\}}\|_2
=\sqrt{d_lP_{ll}}$ for each $l$. In particular the first bound
controls the unweighted Euclidean norm outside $E_j$.
Evaluating at the old and new maximizers gives
$\dqlpr_i a_j^0=e_i+2d_i z_{j,i}$. Thus each partial derivative
is in $[0,2]$ and is $2\eta$-Lipschitz in each coordinate.
Since $2x_i z_i-z_i^2\le x_i^2\le x_i$, we have
$a_j^0(x)\le x(V)$, with equality at every query $Q\in\dqlQ_j$
by taking $z=Q$. Also $z_j(\varnothing)=0$ since the hull contains zero.

\paragraph{An approximation by random restrictions}
Let $\upsilon$ be the uniform probability distribution on $\dqlQ_j^+$.
For a probability vector $w$ on $\dqlQ_j^+$, write
$z(w)=\sum_Qw_Q Q$ and
$D_{\rm KL}(w\Vert\upsilon)=\sum_Qw_Q\log(w_Q/\upsilon_Q)$,
where a zero summand is zero. Set $\xi=(\log n)/20$.
For $I,X\subseteq V$ define
\[
 H_I(X)=\max_w\left\{
 \sum_{i\in I}d_i(2X_i z_i(w)-z_i(w)^2)
 -\xi^{-1}D_{\rm KL}(w\Vert\upsilon)\right\}.
\]
Choose $I$ by including each coordinate independently with probability
$1/b$. Independently choose $X$ by including $i$ with probability $x_i$,
independently over the coordinates. Define
\begin{equation*}
 \mathcal{M}_j(x)=b\,\mathbb E H_I(X),\qquad
 \widetilde a_j(x)=\langle e,x\rangle+\mathcal{M}_j(x).
\end{equation*}
These expectations define functions of the transcript. No random
choices are required of the algorithm or of the oracle.
The score for an included coordinate is at most $d_iX_i$, so
$\widetilde a_j(x)\le x(V)$. Taking a fixed maximizer for $a_j^0(x)$
inside the expectation and using $D_{\rm KL}(w\Vert\upsilon)\le\log(L+1)\le\log n$
gives
\begin{equation}
 a_j^0(x)-20b\le\widetilde a_j(x)\le x(V).
 \label{eq:dql-maskfit}
\end{equation}

The function $\mathcal{M}_j$ is multilinear. Uniformly on the cube, for any
coordinate indices $i,l,v$,
\begin{equation}
 0\le\dqlpr_i \mathcal{M}_j\le 2d_i,\qquad
 |\dqlpr_{il}\mathcal{M}_j|\le 2/b,\qquad
 |\dqlpr_{ilv}\mathcal{M}_j|\le 4/b^2 .
 \label{eq:dql-maskdiff}
\end{equation}
Indeed, changing $X_i$ from zero to one increases $H_I$ by a number
in $[0,2d_i]$ if $i\in I$, and has no effect otherwise. A derivative
in distinct coordinates is $b$ times an expected difference that
vanishes unless all these coordinates belong to $I$. A repeated
derivative vanishes identically.

We also need a bound on the sum of the masked derivatives. If
$O\subseteq V$ satisfies $|Q\cap O|\le n^{0.35}$ for every query of
the batch, then, uniformly in $x$,
\begin{equation}
 \sum_{i\in O}\dqlpr_i \mathcal{M}_j(x)=O(n^{0.45})=o(k).
 \label{eq:dql-masksum}
\end{equation}
To prove this, fix $I,X$ and denote the maximizing distribution for
$H_I(X)$ by $w^0$. The entropy term gives a unique positive optimizer.
The objective at any $w$ is at most
$H_I(X)-\xi^{-1}D_{\rm KL}(w\Vert w^0)$.
This follows by taking the tangent of the concave quadratic term at
$w^0$ and using the first-order condition on the probability simplex.
For $i\notin I$, adding the coordinate $i$ to $I$ with $X_i=0$
decreases the optimum by at most $d_i z_i(w^0)^2$, by testing $w^0$.
Adding it with $X_i=1$ increases the optimum by at most
\[
 \max_w \left(2d_i z_i(w)-\xi^{-1}D_{\rm KL}(w\Vert w^0)\right)
 =\xi^{-1}\log\big(1+(e^{2d_i\xi}-1)z_i(w^0)\big).
\]
Indeed, let $w_Q^*=w_Q^0 e^{2d_i\xi Q_i}/Z_*$ with $Z_*$
the normalizing sum. The objective in this maximum is
$\xi^{-1}(\log Z_*-D_{\rm KL}(w\Vert w^*))$, maximized at $w^*$. The two bounds sum to at most
$O(n^{1/10})z_i(w^0)$. In the derivative $\dqlpr_i \mathcal{M}_j$,
the factor $b$ cancels the probability of including $i$.
The remaining mask has the law of $I$ conditioned on $i\notin I$.
For the nonnegative upper bound just obtained we may remove this
conditioning at a cost of at most $(1-1/b)^{-1}$. We can now use
the same $I,X,w^0$ for the sum over $i$. Since
$\sum_{i\in O}z_i(w^0)\le n^{0.35}$, this proves
\eqref{eq:dql-masksum}.

\paragraph{Combining the two functions}
Let $\varphi(s)$ equal $0$ for $s\le-b/2$, $(s+b/2)^2/(2b)$
for $|s|\le b/2$, and $s$ for $s\ge b/2$. Define
\[
 a_j=a_j^0+\varphi(\widetilde a_j-b-a_j^0).
\]
The gradient of $a_j$ is a convex combination of the two gradients.
Its partial derivatives lie in $[0,2]$ and have coordinatewise
Lipschitz constant $O(\eta+1/b)$. From \eqref{eq:dql-maskfit},
\begin{equation}
 a_j(Q)=|Q|\quad(Q\in\dqlQ_j),\qquad
 a_j(x)\le x(V),\qquad |a_j(x)-\widetilde a_j(x)|\le21b .
 \label{eq:dql-fit}
\end{equation}
In the transition interval both arguments of the smoothed maximum
are at most $x(V)-b/2$ and the smoothing adds at most $b/2$.
In particular,
\begin{equation}
 \dqlpr_i a_j(x)\le 2\dqlI_{\{i\in E_j\}}+
 \dqlpr_i \mathcal{M}_j(x)+2\dqlI_{\{i\notin E_j\}}z_{j,i}(x).
 \label{eq:dql-innergrad}
\end{equation}
On $E_j$, use $e_i+2d_i z_{j,i}\le1+d_i\le2$.

\subsection{Weights and derivatives across batches}
We now analyze the cutoff in \eqref{eq:dql-online}.
Define two sets of weights without the cutoff by
\[
 p_j=\frac{e^{(a_j-jJ)/\beta}}
              {1+\sum_{l=1}^p e^{(a_l-lJ)/\beta}},\qquad
 \widetilde p_j=\frac{e^{(\widetilde a_j-jJ)/\beta}}
              {1+\sum_{l=1}^p e^{(\widetilde a_l-lJ)/\beta}} .
\]
The remaining weight in each case is assigned to the constant zero
score. By \eqref{eq:dql-fit} the two corresponding weights differ
by a factor between $e^{-42b/\beta}$ and $e^{42b/\beta}$.
For arbitrary coordinates $i,l$, differentiation gives
\begin{align}
 |\dqlpr_i p_j|&=O(p_j/\beta),&
 |\dqlpr_i \widetilde p_j|&=O(\widetilde p_j/\beta),&
 |\dqlpr_{il}\widetilde p_j|&=O(\widetilde p_j/(\beta b)).
 \label{eq:dql-weights}
\end{align}
Indeed, a derivative of a normalized exponential weight equals
that weight times the deviation of the score derivative from its
weighted mean, divided by $\beta$. Differentiating again and using
\eqref{eq:dql-maskdiff} gives the last estimate.

For every $x$ and $i$ we claim that
\begin{align}
 -10^{-3}\le \dqlpr_i A&\le 4,\qquad |\dqlpr_{il}A|\le O(\eta)+O(1/b),
 \label{eq:dql-Ader}\\
 \dqlpr_i A&\le 10^{-3}
 +1.01\sum_{j=1}^p\left[
 \widetilde p_j\big(2\dqlI_{\{i\in E_j\}}+\dqlpr_i \mathcal{M}_j\big)
       +2p_j\dqlI_{\{i\notin E_j\}} z_{j,i}\right].
 \label{eq:dql-Aupper}
\end{align}
Here and below the second derivative estimates for functions with
Lipschitz gradient are understood almost everywhere on coordinate
lines, or equivalently as bounds on the coordinatewise Lipschitz
constants of their first derivatives.

To verify these claims, write $Z=e^{A/\beta}$ and
$Z_0=1+\sum_{j=1}^p e^{(a_j-jJ)/\beta}$. If $j$ is the first
index with $\sigma(u_j)<1$, then for $l\ge j$,
\[
 e^{(a_l-lJ)/\beta}\le e^{A_{j-1}/\beta}e^{-12-40(l-j)} .
\]
Consequently $1\le Z_0/Z\le1+e^{-12}/(1-e^{-40})$, also when
there is no such index. Only one multiplier can be in transition.
All preceding scores form an ordinary log-sum-exp, whose gradient
has entries in $[0,2]$ and whose coordinatewise second derivatives
are $O(\eta+1/b)$ by the same differentiation as for
\eqref{eq:dql-weights}. The derivative of $A$ is the weighted
sum of the score derivatives with weights
$\sigma(u_l)e^{(a_l-lJ)/\beta}/Z$, plus, in the transition case,
\[
 \frac{e^{(a_j-jJ)/\beta}}{Z}\,\sigma'(u_j)
       (1-\dqlpr_i A_{j-1}).
\]
The displayed term has absolute value at most $e^{-12}/4$.
The score weights are at most $(Z_0/Z)p_l$.
This proves the first derivative bound and, by
\eqref{eq:dql-innergrad} and the ratio of the two uncut weights,
\eqref{eq:dql-Aupper}. One can also use $\widetilde p_j$ throughout
\eqref{eq:dql-Aupper}, since $(Z_0/Z)e^{42b/\beta}<1.01$.
Differentiating the displayed term costs $O(1/\beta)$ from
the exponential ratio and the cutoff derivative and
$O(\eta+1/b)$ from the preceding gradient. The sum of the absolute
derivatives of the cutoff score weights is $O(1/\beta)$ by the
quotient rule, since at most one cutoff has nonzero derivative.
This gives the second derivative estimate in \eqref{eq:dql-Ader}.
In particular, integration along unit edges and squares yields
\[
 |\Delta_i A|\le4,\qquad
 |\Delta_i A-\dqlpr_i A|+|\Delta_i\Delta_l A|
      =O(\eta)+O(1/b)\qquad(i\ne l).
\]

On the whole cube we use the final function $A$ to define $g$.
In particular $A(\varnothing)=0$. For any two distinct coordinates
$x,y$, integration on edges and squares and expansion of the exponential
give
\begin{equation}
 \Delta_x g/g=-(1+o(1))/k,\qquad
 \Delta_x\Delta_y g/g=(1+o_*(1))/k^2 .
 \label{eq:dql-derg}
\end{equation}
Indeed $D'=O(H_0)$, $D''=O(H_0/k)$, and
$k^2\Delta_x\Delta_y\log g=o_*(1)$.

\section{Choosing the hidden set}\label{app:selection}

We need a $k$-set $O$ that meets each recorded query in a controlled
number of elements. Near a sparse center we also need to interpolate
these intersection counts. Write $\dqld(X,Y)=|X\triangle Y|$.
\subsection{Decomposing the transcript}

For this decomposition let $\dqlQ$ consist of the recorded sets of size
at most $5k$, including the empty set. We retain a separate bound on the
hidden counts of all recorded sets of size at most $K$. We use $s=4$
levels with the following parameters.
\begin{equation*}
\begin{array}{c|cccc}
 a&1&2&3&4\\ \hline
 m_a&\lceil100\sqrt{k}\rceil&\lceil n^{0.19}\rceil&
       \lceil n^{0.12}\rceil&\lceil n^{0.08}\rceil\\
 R_a&n^{0.51}&n^{0.44}&n^{0.40}&n^{0.31}\\
 N_a&\lfloor\nu n\rfloor&\lfloor n^{0.87}\rfloor&
       \lfloor n^{0.80}\rfloor&\lfloor n^{0.76}\rfloor
\end{array}
\end{equation*}
In particular,
\begin{equation}
 \frac{m_1^2}{k}=O(1),\qquad
 \frac{km_a}{R_a^2}=O(n^{-1/75})\quad(1\le a\le3),\qquad
 \frac{m_4 n^{0.44}}{R_4^2}=o(1/m_4).
 \label{eq:dql-scales}
\end{equation}
For the last estimate, $m_4^2 n^{0.44}/R_4^2=O(n^{-0.02})$.

Start with $\dqlQ^1=\dqlQ$. Call $C\in\dqlQ^a$ sparse at level $a$
if its closed ball of radius $4R_a$ contains at most $N_a$ members of
$\dqlQ^a$. Write $\dqlD_a$ for the set of sparse centers and put
$\dqlQ^{a+1}=\dqlQ^a\setminus\dqlD_a$. For $C\in\dqlD_a$, let
$\dqlQ_{a,C}$ be the family of queries in $\dqlQ^a$ within $4R_a$ of $C$.
Choose a maximal subfamily $\dqlB_a$ of $\dqlQ^{a+1}$ whose members have
pairwise distances greater than $8R_a$. Their closed balls of radius
$4R_a$ are disjoint, so $|\dqlB_a|\le(q+1)/N_a$. By maximality every
member of $\dqlQ^{a+1}$ lies within $8R_a$ of a representative in
$\dqlB_a$.

Exclude from consideration for $O$ every element in the union of these
representatives. Each $C\in\dqlB_a$ with $a\ge2$ is within
$8R_{a-1}$ of a representative at the previous level. Thus $C$ excludes
at most $8R_{a-1}$ new elements. Define
\[
 H_1=5k,\qquad H_a=8R_{a-1}\quad(2\le a\le4),\qquad
 D_0=\sum_{a=1}^4\frac{(q+1)H_a}{N_a}.
\]
The number of excluded elements is at most $D_0$. The first term of $D_0$ is
$(5q_0/\nu+o(1))n$, and each later term is $O(n^{73/75})$.
Consequently the set $V'$ of remaining elements has size at least $n/2$.

We also use the same representatives to control the coordinates of the
batch vectors. Let $\rho=10^{-4}/4$ and define
\begin{align*}
 B_j&=\bigcup_{a=1}^4\ \bigcup_{C\in\dqlB_a}
       \{i\notin E_j:z_{j,i}(C)>a\rho\},\qquad D'_j=E_j\cup B_j,\\
 y_i(x)&=\sum_{j=1}^{p}\widetilde p_j(x)
     \dqlI_{\{i\notin D'_j\}}z_{j,i}(x).
\end{align*}
For a representative $C$ at the first level use $C'=\varnothing$.
At every later level choose a representative $C'$ at the preceding
level within distance $H_a$ of $C$. If a coordinate outside $E_j$ is
added to $B_j$ for the first time at $C$, then
$z_{j,i}(C)-z_{j,i}(C')>\rho$, since $z_j(\varnothing)=0$.
By \eqref{eq:dql-mean}, the squared Euclidean distance between the
vectors outside $E_j$ is at most $\dqld(C,C')\le H_a$. Hence
\[
 |D'_j|\le\frac{\lambda}{\eta}n+\rho^{-2}D_0\le10^{-6}n
\]
for sufficiently large $n$. Here it suffices that
$\lambda/\eta\le10^{-7}$ and $q_0/\nu\le10^{-19}$.

For $Q\in\dqlQ^{5}$ choose $C\in\dqlB_4$ within $8R_4$ of $Q$.
Outside $D'_j$ we have $z_{j,i}(C)\le4\rho=10^{-4}$. Convexity of
$u\mapsto(u_+)^2$, where $u_+=\max\{u,0\}$, gives
\[
 \sum_i(y_i(Q)-10^{-4})_+^2
 \le\sum_{j=1}^p\widetilde p_j(Q)
       \sum_{i\notin D'_j}(z_{j,i}(Q)-z_{j,i}(C))^2
 \le32R_4.
\]
We may assign any unused weight to the zero vector. In particular the
deterministic set $Y_Q=\{i:y_i(Q)>2\cdot10^{-4}\}$ has size at most
$32\cdot10^8 R_4$.

\subsection{Selecting the hidden set and fitting the local counts}

There is a $k$-set $O\subseteq V'$ satisfying
\begin{align}
 |Q\cap O|&\le n^{0.35} &&\text{for every recorded }Q\text{ with }|Q|\le K,
 \notag\\
 |Q\cap O|&\le m_a &&(Q\in\dqlQ^a,\ 1\le a\le4),\notag\\
 |Q\cap O|,\ |Y_Q\cap O|&\le t &&(Q\in\dqlQ^5),\notag\\
 |D'_j\cap O|&\le10^{-4}k &&(1\le j\le p).
 \label{eq:dql-hits}
\end{align}
Moreover each $C\in\dqlD_a$ has a vector $z^{a,C}$ such that
\begin{align}
 z^{a,C}(Q)&=|Q\cap O|\qquad(Q\in\dqlQ_{a,C}),\notag\\
 \|z^{a,C}\|_\infty&\le100,\qquad
 \|z^{a,C}\|_2\le0.01\sqrt{k},\qquad
 \|z^{4,C}\|_2^2\le n^{0.44}\quad(C\in\dqlD_4).
 \label{eq:dql-linear}
\end{align}
Here $z^{a,C}(Q)$ denotes the sum of the indicated coordinates.

Set $\pi=k/|V'|\le2k/n$ and $\mu=\pi\dqlI_{V'}$.
We use Bennett's, Bernstein's and Hoeffding's inequalities for
independent bounded variables~\cite[Ch.~2]{BLM2013}.
Sample independent Bernoulli variables $\xi_i$ with means $\mu_i$. We will condition on
$\sum_i\xi_i=k$, an event of probability at least $1/(n+1)$ because
$k$ is a mode of this binomial law. For any fixed set with $v$ elements
in $V'$, the probability of at least $w$ hits is at most
$(ev\pi/w)^w$ for each positive integer $w$. For all queries of size
at most $K$ the mean is $O(n^{1/3}\log n)=o(n^{0.35})$.
At level one $5k\pi\le10\sqrt{k}\le m_1/10$. At levels $a=2,3,4$
only the difference from the previous representative can contribute,
and $8R_{a-1}\pi/m_a=O(n^{-1/75})$. For $Q\in\dqlQ^5$ the means for
$Q$ and $Y_Q$ are $O(R_4\pi)=O(n^{-7/300})$. Taking $w=t=1000$
suffices even after a union bound. Finally, the mean for $D'_j$ is at
most $2\cdot10^{-6}k$. Using the ceilings of the respective thresholds
where necessary, we see that the probability of any failure in
\eqref{eq:dql-hits} is $o(1/n)$.

For a sparse center let $P$ denote the orthogonal projection onto the
span of the incidence vectors of $\dqlQ_{a,C}$. Write $X=\xi-\mu$ and
set $z^{a,C}=\mu+PX$. For each local query $Q$, we have $PQ=Q$, so
$\langle Q,\mu+PX\rangle=\langle Q,\xi\rangle$.
This gives the interpolation equalities in \eqref{eq:dql-linear}. For each row of $P$, the sum $\sum_j P_{ij}X_j$ consists
of independent centered terms bounded in absolute value by one, of
total variance at most $\pi\sum_j P_{ij}^2=\pi P_{ii}\le\pi$.
Bennett's inequality gives
\[
 \Pr\big(|(PX)_i|\ge99\big)
 \le2\exp\big(-(\pi+99)\log(1+99/\pi)+99\big)
 \le n^{-30}
\]
for sufficiently large $n$. This proves the desired maximum norm bound
simultaneously for all centers with failure probability $o(1/n)$.

To control the Euclidean norm, write
\[
 \|PX\|_2^2=X^\top P X
 =\sum_iP_{ii}X_i^2+Z,\qquad
 Z=\sum_{i\ne j}P_{ij}X_iX_j .
\]
The diagonal sum has mean at most $\pi N_a$, since
$\operatorname{tr} P\le N_a$. Its summands lie in $[0,1]$ and their
total variance is at most $\pi N_a\le2k$. Bernstein's inequality
bounds the probability of exceeding $\pi N_a+n^{0.38}$ by
$\exp(-\Omega(n^{0.76}/k))$.

For the off-diagonal sum take an independent random subset $J_0$ of
$V$ by including each element with probability $1/2$ independently.
For fixed $X$ we have
\[
 Z=4\mathbb E_{J_0} Z_{J_0},\qquad
 Z_{J_0}=\sum_{i\in J_0,\,j\notin J_0}P_{ij}X_iX_j .
\]
For fixed $J_0$, condition on $(X_i)_{i\in J_0}$. The coefficient vector
of the remaining independent centered variables has squared norm at
most $A=\sum_{i\in J_0} X_i^2$, since $P$ is a contraction. Hoeffding's
inequality gives a conditional tail at most $2\exp(-2u^2/A)$ at
absolute value $u>0$, with zero tail if $A=0$. Integrating this tail,
for $w=\lceil10\log n\rceil$ we obtain
\[
 \mathbb E[|Z_{J_0}|^{2w}\mid (X_i)_{i\in J_0}]\le 2w!\, A^w.
\]
Since $A\le\sum_i\xi_i+\|\mu\|_2^2$ and $\|\mu\|_2^2=\pi k\le k$,
a binomial upper tail bound gives
$\mathbb E A^w\le(3k)^w+n^w\exp(-\Omega(k))\le(4k)^w$.
Jensen's and Markov's inequalities now yield
\[
 \Pr(|Z|>n^{0.38})
 \le 4^{2w}\,2w!\,(4k)^w n^{-0.76w}=n^{-\omega(1)}.
\]
The two bounds apply to all sparse centers simultaneously with failure
probability $o(1/n)$. Hence
\[
 \|z^{a,C}\|_2^2
 \le 2\pi k+2\pi N_a+4n^{0.38}.
\]
This is at most $(4\nu+o(1))k$ at level one and $o(k)$ at the later
levels. At level four it is $O(n^{0.76-1/3})=o(n^{0.44})$.
The total failure probability is $o(1/n)$, less than the probability
that the sample has size $k$. Fix a successful sample of size $k$ and
let $O$ be its support.

\section{Constructing the extension}\label{app:extension}

Fix a hidden set and local vectors as in \eqref{eq:dql-hits} and
\eqref{eq:dql-linear}. Recall $F$ and $X$ from
\eqref{eq:dql-F} and \eqref{eq:dql-match}. We use $x,y$ for ordinary
coordinates and $i,j$ for hidden coordinates when taking differences.
For fixed $T$, each candidate for $W$ will be submodular in $U$.
In the ordinary coordinates we bound the sizes of the differences
so that the term $1-g(T)(1-r/k)$ in $F$ controls their signs.

\subsection{Difference estimates and truncation}
Put $X_0=X-l(T)r$. We remove this linear term temporarily to keep
the hidden increments bounded for bounded $r$, even in the range
where $D'$ is large.
For all $T$ and $r\le 10^6m_1$ we have
\begin{align}
 X_0&=-r^2/2+O(r+r^3/k+H_0r^2/k),\notag\\
 \Delta_i X_0&=c_0(1-2\partial_i A(T\cup U))-r-1/2+
    o_*(1)+O((r+1)^2/k+H_0(r+1)/k),\notag\\
 \Delta_i\Delta_j X_0&=-1+o_*(1),\qquad
 |\Delta_xX_0|=O(1+H_0r/k),\notag\\
 |\Delta_x\Delta_yX_0|+|\Delta_x\Delta_iX_0|&=o_*(1).
 \label{eq:dql-Xdiff}
\end{align}
Here $i,j$ are distinct hidden coordinates and $x,y$ are distinct
ordinary coordinates. For bounded $r$ we also have
$|\Delta_xX_0|=o_*(1)$. To check these formulas, take the logarithm
of the ratio of the two $g$ values. After the term $-r/k$, its numerator
over $k^2$ is
\[
 -c_0r+2c_0(A(T\cup U)-A(T))-l(T)r+O(H_0r^2/k).
\]
Expand to second order for the value. For a hidden addition, write
$S=T\cup U$, multiply the ratio by $k^2(1-g(S\cup\{i\})/g(S))$ and subtract $k+l(T)$.
The two hidden differences follow directly from \eqref{eq:dql-derg}.
For an ordinary increment the numerator changes by $O(1+H_0 r/k)$,
and its ordinary and mixed second differences are $o_*(1)$, using
$D'''=O(H_0/k^2)$. The separate term $l(T)r$ obeys the same bounds.
For bounded $r$, telescope $\Delta_x A$ across the hidden additions.
This proves \eqref{eq:dql-Xdiff}.

We use two successive truncations. The inner one preserves the
prescribed values for small $r$. The outer one controls ordinary
differences when $r$ is close to $k$. For real $z$, level $a$ and
width $v>0$, define
\[
 \phi_{a,v}(z)=
 \begin{cases}
 z,&z\le a-v,\\
 a-(a+v-z)^2/(4v),&a-v\le z\le a+v,\\
 a,&z\ge a+v.
 \end{cases}
\]
This is nondecreasing and concave, with derivative in $[0,1]$ and
derivative Lipschitz constant $1/(2v)$. For any scalar function $Y$,
\begin{equation}
 |\Delta_x\Delta_y \phi_{a,v}(Y)|
 \le |\Delta_x\Delta_yY|+|\Delta_xY|\,|\Delta_yY|/(2v).
 \label{eq:dql-chain}
\end{equation}
Indeed one may first change the length of an increment, and then
translate its starting point with its length fixed.
A nondecreasing concave function of a monotone submodular function is
again monotone submodular, as follows by comparing increments.

In each of the first four levels, and for the last candidate indexed
by $\infty$, we will specify $Y,C,w$ and use the operation
\begin{equation}
 W=\phi_{Ck,w}(Cr+Y+Z)-Cr,\qquad
 Z=l(T)\min(r,2m_1).
 \label{eq:dql-cap}
\end{equation}
Here $C,w$ are positive constants for the candidate, independent of
$T,U$, but may depend on $n$. The function $Z$ is monotone submodular
in $U$. We have
\[
 0\le Z\le 2H_0m_1=O(n^{0.70}),\quad
 |\Delta_x Z|=O(n^{0.03}),\quad
 |\Delta_x\Delta_yZ|=O(n^{-0.63}),\quad
 |\Delta_x\Delta_i Z|=O(H_0/k).
\]
The third bound follows from $H_0m_1/k^2=O(n^{-0.64})$.
Whenever $Cr+Y$ is monotone submodular in $U$, the resulting $W$
is submodular in $U$.

\subsection{The first three levels}
For $1\le a\le3$ and a sparse center $Q_0\in\dqlD_a$, use
$m=m_a$, $z=z^{a,Q_0}$, $D_1=100m$, $C=10^4D_1$, $w=D_1 k/10$.
Only $T$ with $\dqld(T,Q_0\setminus O)\le R_a+2$ are needed.
In this neighborhood
\begin{equation}
 |z(T\cup U)|\le m+100(R_a+m+2)+\sqrt k\|z\|_2\le k/20
 \label{eq:dql-zlocal}
\end{equation}
for all $U$, using the fit at $Q_0$.
Put
\begin{align*}
 G&=\begin{cases}
 \phi_{3D_1m,D_1m}(X_0+D_1 r),&r\le5m,\\
 3D_1m,&r>5m,
 \end{cases}\\
 Y&=D_1r-2D_1z(T\cup U)+G.
\end{align*}
The argument of the inner truncation has positive hidden increments
between $90m$ and $110m$ through $5m$ by \eqref{eq:dql-Xdiff},
since $m$ grows polynomially and the error there is $o(m)$.
It is submodular in $U$. It is untruncated through $m$ and above
$4D_1m$ from $5m-2$ to $5m$. Thus the continuation by a constant
preserves both signs. As $\|z\|_\infty\le100$, $Cr+Y$ is monotone
submodular in $U$. At every local query $z(T\cup U)=r\le m$.
Consequently $Y=X_0$, and \eqref{eq:dql-cap} is untruncated there,
giving $W_{a,Q_0}=X$. If $r\ge(1-10^{-6})k$, \eqref{eq:dql-zlocal}
gives $Y\ge D_1k/2$ and $W_{a,Q_0}=C(k-r)$.

For reference, throughout the neighborhood,
\begin{align}
 |W_{a,Q_0}|&=O(km),&
 |\Delta_i W_{a,Q_0}|&=O(m+H_0),&
 |\Delta_x W_{a,Q_0}|&=O(m),\notag\\
 |\Delta_x\Delta_y W_{a,Q_0}|+|\Delta_x\Delta_i W_{a,Q_0}|&=o_*(1).
 \label{eq:dql-sparsediff}
\end{align}
For the inner truncation the extra mixed term in \eqref{eq:dql-chain}
is $O((1+H_0m/k)/m)=o(1)$, and the ordinary term is smaller.
The outer one adds $O((m+H_0)/k)$ at most. This also explains why
$m_1^2/k$ need not tend to zero.

\subsection{A common function for the two final candidates}
We will use the fourth level on a scale smaller than $\sqrt k$.
Its candidate and the one used for the remaining queries must therefore
agree up to a smaller error than the sizes of the candidates themselves.
We give them a common part. Its linear coefficients are chosen so
that their sum is positive, and so that at the remaining queries
their individual values are below the corresponding increments of
$X_0$. A truncation makes this common part independent of $T$ near
$r=k$.

Let $\lambda_O(T)$ be the $(t+1)$-st largest of the $y_i(T)$ for
$i\in O$. Define
\begin{align}
 d_i(T)&=1.01\sum_{j=1}^p\widetilde p_j(T)
 \left(2\dqlI_{\{i\in D'_j\}}+\partial_i \mathcal{M}_j(T)\right)
       +2.02(y_i(T)-\lambda_O(T))_+,\notag\\
 v_i(T)&=c_0/4-2c_0 d_i(T),\qquad
 \widehat v_i(T)=\min\{v_i(T),c_0/3-2c_0\partial_i A(T)\}.
 \label{eq:dql-densecoef}
\end{align}
We claim
\begin{align}
 |v_i|, |\widehat v_i|&\le15c_0, &
 \sum_{i\in O} v_i&\ge c_0k/5,&
 |\Delta_x v_i|+|\Delta_x\widehat v_i|&=o_*(1),\notag\\
 \sum_{i\in O}|\Delta_x v_i|&=o_*(1)\sqrt k,&
 \sum_{i\in O}|\Delta_x\Delta_y v_i|&=o_*(1).
 \label{eq:dql-vdiff}
\end{align}
Indeed the positive part is supported on at most $t$ indices, and
$|D'_j\cap O|\le10^{-4} k$. The masked gradient sum is $o(k)$ by \eqref{eq:dql-masksum}.
For the smooth sum in $d_i$, the sums of absolute first and second
differences are $O(k/b)$ and $O(k/b^2)$ by the product rule and
\eqref{eq:dql-maskdiff} and \eqref{eq:dql-weights}.
On any edge, $y_i$ changes by $o_*(1)$, using the coordinate bound
on $z_j$ outside $E_j$. The order statistic is $1$-Lipschitz in
the maximum norm. The positive parts on a square have combined
support of size at most $4t$, so the individual edge bounds suffice
also for their second differences. This proves \eqref{eq:dql-vdiff}.

At any remaining query $Q=T\cup U\in\dqlQ^5$, at most $t$ hidden
indices have $y_i(Q)>2\cdot10^{-4}$. Since $r\le t$, this implies
$\lambda_O(T)\le3\cdot10^{-4}$ for our parameter choices.
The bound on $\partial_i A$ in \eqref{eq:dql-Aupper} then gives
$\partial_i A(T)\le d_i(T)+10^{-3}+2.02\lambda_O(T)$.
In particular $\widehat v_i(T)=v_i(T)$ for all $i\in O$ at this $T$.

Put $C_0=100c_0$ and
\begin{equation*}
 V_0(T,U)=\phi_{(C_0+1)k,k/10}\left(C_0 r+\sum_{i\in U}v_i(T)\right)-C_0r.
\end{equation*}
This equals the sum of the $v_i$ for $r\le k/2$. For
$r\ge(1-10^{-6})k$ it equals $C_0(k-r)+k$ by
\eqref{eq:dql-vdiff}. It is submodular in $U$ with hidden increments
of absolute value at most $C_0$. Its ordinary first differences
are at most $o_*(1)\sqrt k$, and its ordinary second and mixed
differences are $o_*(1)$ by \eqref{eq:dql-chain}.

\subsection{The fourth level and the remaining queries}
In this subsection put $m=m_4$, $D_4=10^5m$, $C=10^4D_4$ and $w=k/10$.
The same $C,w$ are used in \eqref{eq:dql-cap} for all the candidates
in this subsection.

First define the candidate for $\dqlQ^5$ by
\begin{align*}
 G_\infty&=
 \begin{cases}
 \displaystyle\phi_{45c_0t,12c_0t}\left(X_0-\sum_{i\in U}\widehat v_i(T)\right),
                  &r\le180t,\\
 45c_0t,&r>180t,
 \end{cases}
 &Y_\infty&=V_0+G_\infty .
\end{align*}
Through $180t$ the hidden increments of the argument of $\phi$ lie
between $c_0/2$ and $25c_0$. For the lower bound use
$\partial_i A(T\cup U)=\partial_i A(T)+o_*(1)$, the minimum in
\eqref{eq:dql-densecoef}, \eqref{eq:dql-Xdiff}, and $c_0=10^6t$.
For the upper bound use $|\partial_i A|\le4$.
The argument starts at zero and is submodular in $U$. The inner
truncation is inactive through $t$ and constant from $180t-2$ onwards.
Consequently $G_\infty$ is monotone submodular in $U$ and has
ordinary first, ordinary second and mixed differences $o_*(1)$,
using the bounded-$r$ estimates for $X_0$ and the coefficients.
At each query of $\dqlQ^5$ we have $Y_\infty=X_0$ because
$\widehat v_i=v_i$ there.

For $Q_0\in\dqlD_4$ write $z=z^{4,Q_0}$. Let
$e_i^*=2(z_i-1/4)_+$ and choose a smooth function $\chi$ equal
to the identity on $[-n^{0.20},n^{0.20}]$ with
$|\chi|=O(n^{0.20})$, $|\chi'|=O(1)$ and
$|\chi''|=O(n^{-0.20})$, by scaling a fixed smooth truncation.
We use
\begin{align*}
 I&=X_0-\sum_{i\in U}v_i(T)+D_4\sum_{i\in U} e_i^*
                  +2D_4(r-z(U)),\\
 G_4&=\begin{cases}
 \phi_{500D_4m,100D_4m}(I),&r\le1000m,\\
 500D_4m,&r>1000m,
 \end{cases}\\
 Y_{4,Q_0}&=V_0-D_4\sum_{i\in U}e_i^*-2D_4\chi(z(T))+G_4.
\end{align*}
The use of $e_i^*$ limits the cost of the correction at large $r$.
Indeed $0\le e_i^*\le 2 z_i^2$ and
$3/2\le e_i^*+2(1-z_i)\le202$.
By \eqref{eq:dql-Xdiff} the hidden increments of $I$ through $1000m$
are between $D_4$ and $204D_4$ for large $n$. Thus $G_4$ is monotone
submodular in $U$ by the same truncation argument. For a local query
we have $z(T)+z(U)=r\le m$, so $|z(T)|\le101m$, $\chi(z(T))=z(T)$
and $G_4=I$. This gives $Y_{4,Q_0}=X_0$.

For both constructions $Cr+Y$ is monotone submodular in $U$, since
$C>C_0+200D_4$ for large $n$. At the queries just considered,
$Z=l(T)r$, and the outer truncation is inactive. Hence the respective
$W$ in \eqref{eq:dql-cap} equals $X$. Write $W_\infty$ and $W_{4,Q_0}$
for these two types of candidate. Uniformly,
\begin{equation}
 |Y_{4,Q_0}-V_0|+|Y_\infty-V_0|=O(n^{0.52}),\qquad
 |W_{4,Q_0}-W_\infty|=O(n^{0.52}).
 \label{eq:dql-close}
\end{equation}
The first bound uses $\sum_{i\in U}e_i^*\le2\|z\|_2^2\le2n^{0.44}$
and the second follows from the common truncation. Put
$\tau=1/(4C)$ and $\delta=10^{-6}$. For $r\ge(1-\tau)k$,
$V_0=C_0(k-r)+k$, whence $Y\ge k-o(k)$ and
$W=C(k-r)$ for both types. For $r\le(1-\delta)k$ the common outer
truncation is inactive everywhere, since $|Y|+Z=O(k+n^{0.70})=o(Ck)$.

We record the derivative estimates in detail. In the range of $I$,
the sum over at most $1000m$ coefficients $v_i$ has ordinary first
differences $O(1)$, since the smooth terms cost $O(m/b)$ and the
positive parts have bounded support. Its ordinary second differences
are $o_*(1)$ by \eqref{eq:dql-vdiff}. By \eqref{eq:dql-Xdiff},
$I$ has ordinary first differences $O(1)$, hidden differences $O(m)$,
and ordinary second and mixed differences $o_*(1)$. Applying
\eqref{eq:dql-chain} to $G_4$ preserves the last bounds.
The term $D_4\chi(z(T))$ has ordinary first and second differences
$O(n^{0.08})$ and $O(n^{-0.12})$, respectively.
Together with the common part these estimates give, for both candidates,
\begin{align}
 |W|&=O(k+n^{0.70}),& |\Delta_i W|&=O(H_0+m),&
 |\Delta_x W|&=O(\sqrt{k}),\notag\\
 |\Delta_x\Delta_y W|+|\Delta_x\Delta_i W|&=o_*(1),&
 |\Delta_x(W_{4,Q_0}-W_\infty)|&=O(n^{0.08}),&
 |\Delta_i(W_{4,Q_0}-W_\infty)|&=O(n^{0.08}).
 \label{eq:dql-small}
\end{align}
In fact, for $r\ge(1-\delta)k$ we have the stronger estimates
\begin{equation}
 |\Delta_x W|=O(n^{0.08}),\qquad
 |\Delta_x\Delta_y W|=o(n^{-0.08}).
 \label{eq:dql-neartop}
\end{equation}
In this range $V_0$ is independent of $T$, both inner truncations are
constant, and $Z$ is independent of $U$. Thus before the outer truncation
the ordinary differences are $O(n^{0.08})$ and $O(n^{-0.12})$, and
the hidden differences of its argument are $O(C)$.
The extra ordinary and mixed errors from \eqref{eq:dql-chain} are
$O(n^{0.16}/k)$. This proves \eqref{eq:dql-neartop} and covers the
outer transition. Below this range the common terms cancel in both
differences of $W_{4,Q_0}-W_\infty$. For edges crossing the boundary,
the outer truncation is still inactive at both endpoints, since
$\delta$ can be halved in the inactivity estimate.

\subsection{Combining the candidates}
Let $\ell=\log n$ and $h=\lceil10\ell\rceil$. At level $a$ define
nonnegative weights on ordinary sets $T$ by
\[
 f_{a,C}=\big(1-\dqld(T,C\setminus O)/R_a\big)_+^h,\qquad
 S_a=\sum_{C\in\dqlD_a} f_{a,C},\qquad f_{a,*}=(1-S_a)_+^2.
\]
Normalize by $S_a+f_{a,*}$ to get weights $\theta_{a,C}$ and
$\theta_{a,*}$, respectively. The denominator is at least $3/4$.
At $T=C\setminus O$ the weight $\theta_{a,*}$ vanishes.
Use the remaining mass at the next level, that is, take
\begin{equation}
 w_{a,C}=\theta_{a,C}\prod_{j<a}\theta_{j,*},\qquad
 w_\infty=\prod_{j=1}^s\theta_{j,*},\qquad
 W=\sum_{a,C}w_{a,C} W_{a,C}+w_\infty W_\infty .
 \label{eq:dql-mix}
\end{equation}
These weights sum to one and are independent of $U$.

We verify the difference bounds for these weights. Extend the distance
to a Boolean center affinely to the cube, using
$x(V\setminus O)+|C\setminus O|-2x(C\setminus O)$.
For derivatives of order $j=1,2$ in any ordinary coordinates,
\[
 \sum_{C\in\dqlD_a}|\dqlpr^j f_{a,C}|
 \le (h/R_a)^j (q+1)^{j/h} S_a^{1-j/h}.
\]
This follows by differentiating each power and using H\"older's
inequality. The factor $(q+1)^{j/h}$ is bounded. When $S_a\le1$,
the denominator is bounded below by $3/4$ and the derivatives of
$f_{a,*}$ have the same order bounds $O((h/R_a)^j)$.
When $S_a\ge1$, normalization divides by $S_a$ and $f_{a,*}=0$.
The quotient rule gives the bound $O((h/R_a)^j)$ for the sum of
absolute derivatives of the normalized weights in both cases.
The first derivatives are continuous across $S_a=1$ and locally
Lipschitz, so the second-derivative estimates integrate over squares.
Since the radii decrease and there are only four levels, the product
rule in \eqref{eq:dql-mix}, followed by integration, yields
\begin{align}
 \sum_C|\Delta_x w_{a,C}|&=O(\ell/R_a),&
 \sum_C|\Delta_x\Delta_y w_{a,C}|&=O(\ell^2/R_a^2).
 \label{eq:dql-wdiff}
\end{align}
The same bounds hold for $w_\infty$ with $R_s$.
If a center weight is nonzero at a vertex of an edge or square,
every vertex of that edge or square is within $R_a+2$ of its
projected center.

For a recorded $Q=T\cup U\in\dqlQ$, suppose that the mass reaching level $a$
is positive. Then $Q\in\dqlQ^a$ by induction. Every active center
at this level satisfies $\dqld(Q,C)\le R_a+2m_a\le4R_a$, so
the local fit applies. If $Q$ itself is a sparse center,
no mass passes to level $a+1$. Otherwise $Q\in\dqlQ^{a+1}$.
This proves the induction and shows that any mass reaching the last
candidate is covered by the fit on $\dqlQ^5$. We conclude that
$W(T,U)=X(T,U)$ and $F(Q)=H(Q)$ for every $Q\in\dqlQ$.

\subsection{Large queries and the change of formula}
Denote the mixture in \eqref{eq:dql-mix} by $W_{\rm loc}$.
For $|T|\ge3k$ we have a second candidate, which uses the extra
slope in $D$. Set $M=\lceil n^{0.35}\rceil$, $C_f=2H_0M/k$, and define
\[
 G_{\rm far}=
 \begin{cases}
 \phi_{4H_0M,H_0M}(X),&r\le10M,\\
 4H_0M,&r>10M,
 \end{cases}
 \qquad
 W_{\rm far}=\phi_{C_f k,C_f k/100}(C_f r+G_{\rm far})-C_f r .
\]
Indeed, for $r\le10M$, the logarithm of the ratio defining $X$
is exactly
\[
 -r/k-\big((c_0+H_0)r-2c_0(A(T\cup U)-A(T))\big)/k^2 .
\]
Since $M=o(H_0)$ and $H_0=o(k)$, the hidden increments of $X$ are
$(1+o(1))H_0$ uniformly here. Its hidden second differences are
negative by \eqref{eq:dql-derg}. Its ordinary first differences are
$O(1)$ and its ordinary second and mixed differences are $o_*(1)$,
as the term $H_0r$ has no ordinary differences. The inner truncation
is inactive through $M$ and constant from $10M-2$ onwards.
Through $M$ the argument of the outer
truncation is at most $(1+o(1))H_0M$, and from $10M$ onwards it
is above the upper threshold. In fact, by the time it can enter
the outer transition the inner truncation is still inactive,
since $3H_0M>1.01 C_f k$. Thus $W_{\rm far}$ is submodular in $U$,
equals $X$ at all recorded queries of size at most $K$ in this
range of $T$, and equals
$C_f(k-r)$ from $r=10M$ onwards. By \eqref{eq:dql-chain},
\[
 |W_{\rm far}|=O(n^{0.71}),\qquad
 |\Delta_i W_{\rm far}|=O(H_0),\qquad |\Delta_x W_{\rm far}|=O(1),
 \qquad |\Delta_x\Delta_y W_{\rm far}|+|\Delta_x\Delta_i W_{\rm far}|=o_*(1).
\]
For example the additional mixed term in each truncation is $O(1/M)$.

Choose a twice continuously differentiable function $\omega$ with
values in $[0,1]$, zero on $(-\infty,3]$ and one on $[4,\infty)$.
Use the final correction
\begin{equation}
 W=(1-\omega(|T|/k)) W_{\rm loc}+\omega(|T|/k)W_{\rm far}
 \label{eq:dql-switch}
\end{equation}
in \eqref{eq:dql-F}, omitting any term whose coefficient is zero.
In taking differences, the far formula may be
used down to $|T|=3k-2$. The estimates still hold there, since
$D'$ differs from $H_0$ by $O(H_0/k)$ on $[3k-2,3k]$ and
$D''=O(H_0/k)$. For a query in the support of the local term,
$|S|\le5k$. This proves \eqref{eq:dql-match} for all recorded queries
of size at most $K$, including the empty set.

\section{Verification of the extension}\label{app:verification}
It remains to verify the signs of the differences of $F$ on the
entire cube and to check queries of size greater than $K$.

\subsection{Differences of the combined correction}
Write
$u=1-r/k$. Uniformly,
\begin{align}
 |W|&=o(k^2),& |\Delta_i W|+|\Delta_x W|&=o(k),&
 |\Delta_x\Delta_i W|&=o_*(1).
 \label{eq:dql-first}
\end{align}
For $u>\tau$ we have the more precise bounds
\begin{equation}
 |W|/k^2+|\Delta_x W|/k=o(u),\qquad
 |\Delta_x\Delta_y W|\le o_*(1)\,u .
 \label{eq:dql-main}
\end{equation}
Here $o(u)$ means a bound $o(1)u$, uniformly in the indicated range.

Write $a_x(T)=a(T\cup\{x\})$ and similarly for two subscripts.
The second difference of a product satisfies
\[
 \Delta_x\Delta_y(ab)
 =a_{xy}\Delta_x\Delta_y b+(\Delta_x a)_y\Delta_y b
  +(\Delta_y a)_x\Delta_x b+b\,\Delta_x\Delta_y a.
\]
To exploit the cancellation of the common part at the fourth level,
write the local mixture as
\[
 W_{\rm loc}=W_\infty+
 \sum_{a=1}^4\sum_{Q_0\in\dqlD_a}w_{a,Q_0}(W_{a,Q_0}-W_\infty).
\]
For the fourth level, terms involving differences of the weights
contribute at most
\[
 \dqltO(n^{0.52}/R_4),\qquad
 \dqltO(n^{0.52}/R_4^2+n^{0.08}/R_4),\qquad
 \dqltO(n^{0.08}/R_4)
\]
to an ordinary first, an ordinary second and a mixed difference,
respectively. This follows from \eqref{eq:dql-close},
\eqref{eq:dql-small} and \eqref{eq:dql-wdiff}. In particular the
second bound is $o(n^{-0.08})=o(\tau)$. For each $a\le3$ the
corresponding bounds are
\[
 \dqltO(km_a/R_a),\qquad
 \dqltO(km_a/R_a^2+(m_a+\sqrt k)/R_a),\qquad
 \dqltO((m_a+H_0)/R_a),
\]
because $n^{0.70}=o(km_a)$ for these levels.
All three bounds divided respectively by $k,1,1$ are $o(1)$.
The first bound divided by $k$ is in fact $o(\tau)$.
When $\tau<u\le\delta$, replace the second bound for $a\le3$ by
\[
 \dqltO\left((km_a u+n^{0.70})/R_a^2+n^{0.08}/R_a\right)=o(u),
\]
since $W_{a,Q_0}=10^6m_a(k-r)$ there and
\eqref{eq:dql-neartop} applies to $W_\infty$. The exponent
$0.70-2(0.40)=-0.10$ is strictly below $-0.08$.

Terms in which no weight is differenced are bounded by convex
combination. For $u>\delta$ use \eqref{eq:dql-sparsediff}
and \eqref{eq:dql-small}, with $\delta$ an absolute constant.
For $\tau<u\le\delta$ the first three levels have zero ordinary
differences and \eqref{eq:dql-neartop} gives $o(\tau)$ for the others'
ordinary second differences. The uniform value bound $O(km_1)$
and ordinary first-difference bound
$\dqltO(\sqrt k+\sum_{a\le3}km_a/R_a+n^{0.52}/R_4)$
give the first claim in \eqref{eq:dql-main}.
Finally, the first and second differences of $\omega(|T|/k)$ are
$O(1/k)$ and $O(1/k^2)$. The same product rule gives
\eqref{eq:dql-first} and \eqref{eq:dql-main} for \eqref{eq:dql-switch}
because the far candidate also has zero ordinary differences for
$u\le\delta$.

\subsection{Monotonicity and submodularity}
All weights are independent of $U$, so $W$ is submodular in $U$.
This proves the sign of the hidden second differences of $F$.
For every hidden element $i$,
\[
 \Delta_i F=g(T)\left(\frac1k+\frac{\Delta_i W}{k^2}\right)>0.
\]
An ordinary difference of this identity, by \eqref{eq:dql-derg} and
\eqref{eq:dql-first}, gives
$\Delta_x\Delta_i F=-(1+o_*(1))g(T)/k^2<0$.

For $u>\tau$, the leading ordinary first and second differences
of $F$ are $u(1+o(1))g(T)/k$ and $-u(1+o_*(1))g(T)/k^2$.
By \eqref{eq:dql-main}, the correction terms have absolute values
$o(u)g(T)/k$ and $o_*(1)u g(T)/k^2$, respectively. Indeed for
the latter estimate, after factoring out $g(T)/k^2$, sum the bounds
for $|W|/k^2$, the ordinary first differences divided by $k$,
and the ordinary second difference. Ratios of adjacent values of $g$
are $1+O(1/k)$. This proves both signs for our choices of constants.

For $0\le u\le\tau$, every active candidate equals its respective
constant times $k-r$. Let $D_*(T)$ denote the weighted average of
these constants, including the far formula. In the local mixture
the fourth level and the remaining candidate have the same constant
$C$, so the local coefficient can be written
\[
 C+\sum_{a=1}^3\sum_{Q_0\in\dqlD_a}w_{a,Q_0}(10^6m_a-C).
\]
Consequently $D_*=o(k)$, $|\Delta_x D_*|=o(1)$ and
$|\Delta_x\Delta_y D_*|=o(1/k)$ by \eqref{eq:dql-scales} and
\eqref{eq:dql-wdiff}, since
$\sum_{a\le3}\dqltO(m_a/R_a^2)=o(1/k)$.
The switch to $C_f=o(k)$ preserves these bounds. We now have
\[
 F=1-u g(T)(1-D_*(T)/k).
\]
The first and second differences of $g(T)(1-D_*(T)/k)$ are
$-(1+o(1))g(T)/k$ and $(1+o_*(1))g(T)/k^2$.
This proves the remaining signs and gives $F(O)=1$.
As $F(\varnothing)=0$, the function is also nonnegative.

\subsection{Queries above the cutoff}
For $|S|>K$ put $T=S\setminus O$. Since $|T|>K-k$, we have
by \eqref{eq:dql-exact}
\[
 -\log g(T)\ge (1-c_0/k)|T|/k-2c_0\beta\log(p+1)/k^2
 \ge 8\log n
\]
for sufficiently large $n$. Hence by monotonicity and
\eqref{eq:dql-first}, $F(S)\ge F(T)\ge1-2g(T)>M_0$.
This completes the proof of Lemma~\ref{lem:extension}.

\clearpage
\phantomsection

\end{document}